\documentclass[12pt]{article}
\usepackage{amsmath,amssymb}
\usepackage{subcaption}

\usepackage{amsfonts}
\usepackage{enumerate}
\usepackage{ytableau}
\usepackage[numbers,sort&compress]{natbib}
\usepackage{hyperref}
\numberwithin{equation}{section}
\usepackage{bm}
\usepackage{tikz}
\usepackage{array}
\usepackage{placeins}
\usepackage{blkarray}
\begin{document}

\newcommand{\ii}{\mathrm{i}}
\newcommand{\dd}{\mathrm{d}}
\newcommand{\Tr}{\mathrm{Tr}}
\newcommand{\AdS}{\mathrm{AdS}}
\newcommand{\BCFT}{\mathrm{BCFT}}
\newcommand{\CFT}{\mathrm{CFT}}
\newcommand{\EOW}{\mathrm{EOW}}
\newcommand{\RT}{\mathrm{RT}}
\newcommand{\Sch}{\mathrm{Sch}}
\newcommand{\wcoord}{w}
\newcommand{\wbar}{\bar w}
\newcommand{\zz}{z}

\def\eqa{\begin{eqnarray}}
\def\eqae{\end{eqnarray}}
\def\be{\begin{equation}}
\def\ee{\end{equation}}
\def\bea{\begin{eqnarray}}
\def\eea{\end{eqnarray}}
\def\ba{\begin{array}}
\def\ea{\end{array}}
\def\bd{\begin{displaymath}}
\def\ed{\end{displaymath}}
\def\eg{{\it e.g.~}}
\def\ie{{\it i.e.~}}
\def\tr{{\rm tr}}
\def\>{\rangle}
\def\<{\langle}
\def\del{\delta}
\def\e{\epsilon}
\def\vf{\varphi}
\def\tvf{\tilde{\varphi}}
\def\nab{\nabla}
\def\pa{\partial}
\newcommand{\lra}{\leftrightarrow}

\newcommand{\bc}{{\mathbb{C}}}
\newcommand{\br}{{\mathbb{R}}}
\newcommand{\bz}{{\mathbb{Z}}}
\newcommand{\bp}{{\mathbb{P}}}

\def\nn{\nonumber \\}

\newcommand{\red}{\textcolor[RGB]{255,0,0}}
\newcommand{\blue}{\textcolor[RGB]{0,0,255}}
\newcommand{\green}{\textcolor[RGB]{0,255,0}}
\newcommand{\cyan}{\textcolor[RGB]{0,255,255}}
\newcommand{\magenta}{\textcolor[RGB]{255,0,255}}
\newcommand{\yellow}{\textcolor[RGB]{255,255,0}}
\newcommand{\sky}{\textcolor[RGB]{135, 206, 235}}
\newcommand{\orange}{\textcolor[RGB]{255, 127, 0}}
\def\d{\operatorname{d}}

\title{\textbf{Boundary conditions and sheet reconnection in two-dimensional joining quenches}}
\vspace{14mm}
\author{Ziqi Wang, Zhehan Li and Jia Tian\footnote{wukongjiaozi@ucas.ac.cn}}
\date{}
\maketitle

\begin{center}
	{\it State Key Laboratory of Quantum Optics and Quantum Optics Devices, Institute of Theoretical Physics, Shanxi University, Taiyuan 030006, P.~R.~China\\
	}
\vspace{10mm}
\end{center}

\begin{abstract}
We study two generalizations of the two-dimensional joining quench. First, we join two half-lines with different conformal boundary conditions. The resulting boundary-condition-changing operators at the slit tips modify the entanglement generated by the join. In the critical Ising model with opposite fixed spins, the excess R\'enyi entropy on the plateau increases with the R\'enyi index. This ordering rules out an independent entangled pair added to the homogeneous joining state. Second, we cut an initial junction and reconnect four half-lines into two decoupled lines. The entanglement between the two final lines is conserved during their subsequent decoupled evolution, while its distribution over finite intervals depends on the theory. In the free Dirac theory, the mutual information between two unions of intervals equals the sum over cross-line pairs. In the holographic theory, every pair can have vanishing mutual information at order $c$ even as the mutual information between the unions grows logarithmically with the inverse slit width.
\end{abstract}

\baselineskip 18pt
\newpage

\tableofcontents

\section{Introduction}
\label{sec:intro}

What happens to the entanglement across a junction when the junction is cut and its two sides are joined to different systems? A local quench lets us follow this redistribution by measuring correlations between intervals as the disturbance passes through them~\cite{Calabrese:2007mtj,Fossati:2026bcc}. In one-dimensional critical systems, two-dimensional conformal field theory (CFT) relates these time-dependent observables to correlation functions in a fixed Euclidean geometry~\cite{Calabrese:2007mtj,Asplund:2013zba,Bajnok:2026fll,Fossati:2026bcc}.

\begin{figure}[tbp]
  \centering
  \includegraphics[width=.94\linewidth]{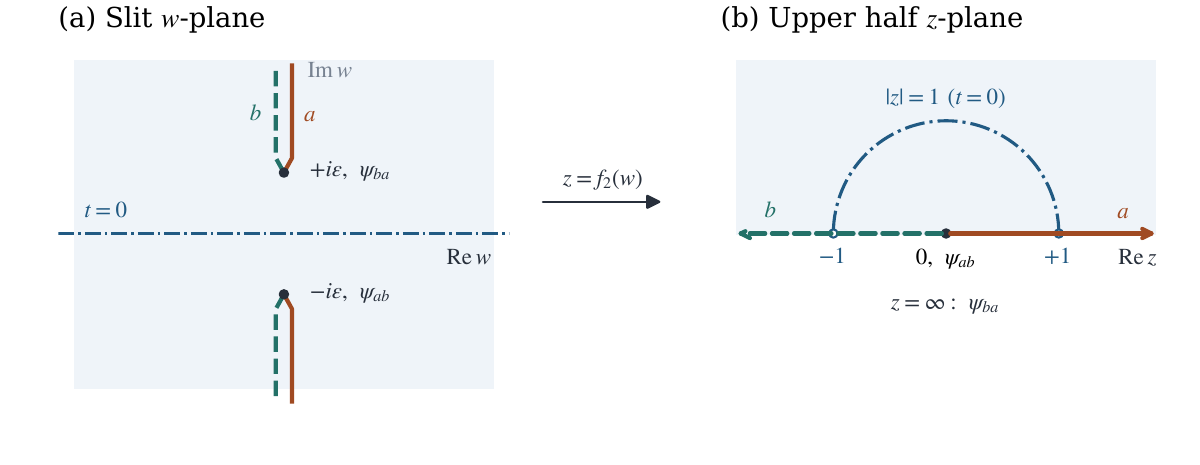}
  \caption{Single joining slit with boundary conditions $a$ and $b$
  on its banks. The map $z=f_2(w)$ sends the tips to $0$ and $\infty$.}
  \label{fig:joining-quench}
\end{figure}

The simplest joining quench couples two previously disconnected half-lines. Its Euclidean preparation maps to the upper half-plane, where boundary conformal field theory (BCFT) gives a description of the join. In holographic models, the corresponding bulk geometry contains end-of-the-world (EOW) branes~\cite{Calabrese:2007mtj,Shimaji:2018czt,Ugajin:2013xxa,Kudler-Flam:2020url}. We first ask how much the entanglement generated by the join depends on the boundary conditions at the two ends. We then use two simultaneous joins to track the entanglement inherited from a junction that we cut.
\paragraph{Joining with distinct boundary conditions.}
The double-slit plane with tips at $w=\pm\ii\epsilon$ can be uniformized by
\begin{equation}
 z=\ii\sqrt{\frac{w+\ii\epsilon}{\ii\epsilon-w}}.
 \label{eq:single-joining-map}
\end{equation}
To generalize the standard joining quench, we assign two boundary conditions $a$ and $b$ to the two banks of the slit (Fig.~\ref{fig:joining-quench}), which map to the opposite halves of the real $z$ axis. When $a\neq b$, the change of boundary condition is represented by a pair of boundary-condition-changing (BCC) operators at $z=0$ and $z=\infty$ \cite{Cardy:1989ir}.
Identical boundary conditions place the preparation in the identity sector, though the conformal map still produces the geometric Cardy--Peschel anomaly \cite{Cardy:1988tk} at the slit tips, which drives the standard joining-quench dynamics.

On the upper half-plane, the two BCC insertions \cite{Affleck:1994nq} describe a boundary quench. Recent studies have considered the massive Lee--Yang model~\cite{Bajnok:2026fll} and general two-dimensional BCFTs \cite{Fossati:2026bcc}. Earlier work~\cite{Vasseur:2014dla} used a boundary quench to study Anderson's orthogonality catastrophe \cite{Anderson:1967zz}.
Our construction thus combines a boundary quench with a joining quench. Alongside the critical Ising CFT, we analyze an $\mathrm{AdS}_3/\mathrm{BCFT}_2$ saddle with intersecting end-of-the-world branes \cite{Geng:2021iyq,Miyaji:2022dna,Biswas:2022xfw} and compare how BCC insertions modify the quench dynamics in the two settings.

\begin{figure}[htbp]
  \centering
  \includegraphics[width=.94\linewidth]{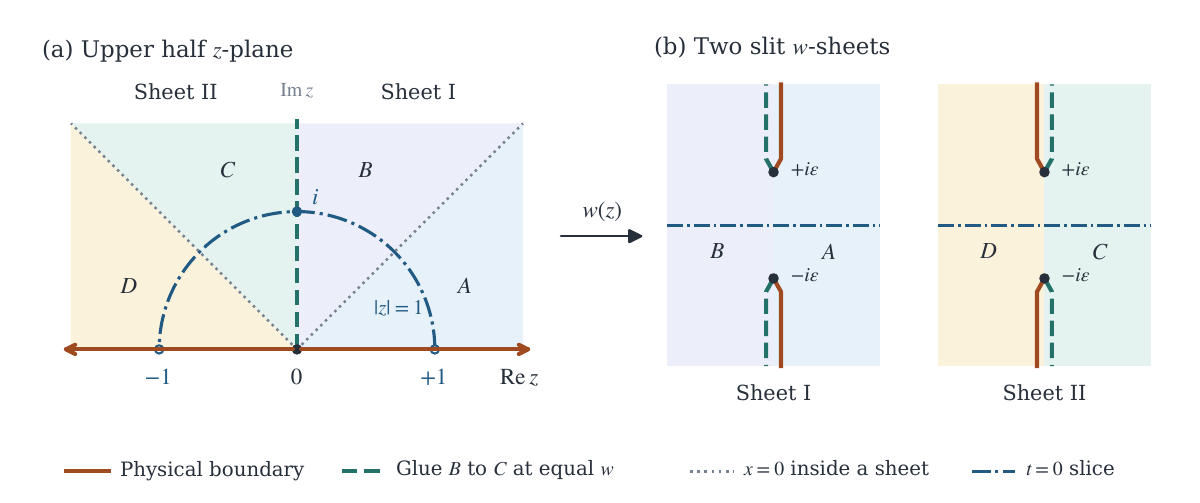}
  \caption{Two-sheet reconnection geometry for \eqref{eq:multi-sheet-map} at $\nu=4$. (a) Uniformized upper half $z$-plane split into sheet~I ($A,B$) and sheet~II ($C,D$). The dash-dotted semicircle $|z|=1$ marks the image of the real $w$ ($t=0$) slices, $z=\ii$ maps to $w=\infty$, and the dotted rays map to $x=0$ inside each sheet.
(b) The two Euclidean slit $w$-sheets, with vertical Euclidean time and slit tips at $w=\pm\ii\epsilon$. The $B$ and $C$ banks of the
    exterior slits are glued at equal $w$, while the $A$ and $D$ banks carry physical boundary conditions.} \label{fig:two-sheet-n4}
\end{figure}

\paragraph{Multi-sheet reconnection.}
Starting from the upper half-plane, we generalize the inverse of \eqref{eq:single-joining-map} to a higher even degree $\nu=2m\ge 4$, mapping the upper half-plane onto $m$ slit sheets, each consisting of two half-lines:
\begin{equation}
 \zeta(w)=\frac{w+\ii\epsilon}{w-\ii\epsilon}
     =(-1)^m(-\ii z)^\nu=z^\nu,\qquad
 w=\ii\epsilon\,\frac{\zeta+1}{\zeta-1},\qquad \nu=2m\ge4.
 \label{eq:multi-sheet-map}
\end{equation}
At $\nu=2$, this reduces to \eqref{eq:single-joining-map}, and we use the same convention throughout Sec.~\ref{sec:multi-sheet-proposal}. On the $t=0$ slice $|z|=1$, \eqref{eq:multi-sheet-map} gives $x=\epsilon\cot(\nu\arg z/2)$, aligning the first sector with $x>0$ as in Fig.~\ref{fig:two-sheet-n4}. Adjacent sectors are joined along the appropriate exterior slit banks. An odd degree would supply an odd number of half-lines, leaving one unmatched when pairing them into final lines. For $m\ge 2$, the first and last sheets each carry a physical boundary along one bank of the slit.
This sewing quench differs from static quantum wire junctions \cite{Calabrese:2011ru}, where a fermion gas lives on a fixed star graph, and from multi-slit local quenches on a single line
\cite{Caputa:2019avh,Lap:2024tws,Lap:2025msq}, which involve multiple slits without sheet sewing.

The conformal map is also closely related to $q$-M\"obius deformations \cite{Miyata:2024gvr,Bai:2024azk}.
Reference~\cite{Kudler-Flam:2023qfl} established an equivalence between a
local joining quench and a M\"obius quench, and Ref.~\cite{Bai:2024azk}
argued that $q$-M\"obius quenches can be interpreted at low temperature
as multi-joining quenches of $q$ independent systems, without specifying
how distinct copies are sewn together or how physical boundaries enter.
Our conformal transformation \eqref{eq:multi-sheet-map} has a $\nu$-fold covering structure analogous to the $q$-fold covering underlying $\mathrm{SL}^{(q)}(2,\mathbb{R})$ deformations and makes explicit how the different sectors are sewn together.
For example, at $\nu=4$, the Euclidean slices below the lower slit tip consist of three components, $A$, $BC$, and $D$, while the $\operatorname{Im}w=0$ slice consists of $AB$ and $CD$. In the narrow-slit limit $\epsilon\to 0$, this prepares a quench that cuts the $BC$ junction while joining $A$ to $B$ and $C$ to $D$, after which real-time evolution acts separately on $AB$ and $CD$. Accordingly, this Euclidean geometry realizes a multi-sheet reconnection quench.

Because the conformal maps \eqref{eq:single-joining-map} and \eqref{eq:multi-sheet-map} do not belong to the global conformal group, they inject energy into the system.
For $z\propto \zeta^{1/\nu}$, the normalized Ward identity gives $\langle T(z)\rangle=h_{ab}/z^2$. Since the M\"obius function $\zeta(w)$ has vanishing Schwarzian derivative and $\zeta'/\zeta=-2\ii\epsilon/(w^2+\epsilon^2)$, we have $\{z,w\}=\frac12(1-\nu^{-2})(\zeta'/\zeta)^2$ and
\begin{equation}
 \langle T(w)\rangle
 =h_\nu(\zeta'/\zeta)^2=-\frac{4h_\nu\epsilon^2}{(w^2+\epsilon^2)^2},
 \qquad h_\nu=\frac{c}{24}(1-\nu^{-2})+\frac{h_{ab}}{\nu^2}.
 \label{eq:joining-unified-stress}
\end{equation}
For the single join one takes $\nu=2$, yielding $h_2=c/32+h_{ab}/4$, whose geometric contribution survives even at $h_{ab}=0$. With the physical stress tensor normalized as $T=-2\pi T_{ww}^{\rm E}$, Lorentzian continuation produces two null energy pulses,
\begin{equation}
 T_{\pm\pm}(x\mp t)
 =\frac{2h_\nu\epsilon^2}{\pi[(x\mp t)^2+\epsilon^2]^2},
 \label{eq:joining-null-pulses}
\end{equation}
which localize on $x=\pm t$ as $(h_\nu/\epsilon)\,\delta(x\mp t)$ for $\epsilon\to 0$. In the holographic intersecting-brane saddle ($h_{ab}^{\rm hol}=\frac{c}{24}(1-\alpha^2)$, Sec.~\ref{sec:bcc-cusp}), Eq.~\eqref{eq:joining-unified-stress} becomes $h_\nu=\frac{c}{24}(1-\alpha^2/\nu^2)$, so a single join ($\nu=2$) with $\alpha=2/\nu_{\rm rec}$ produces the same energy pulse on each half-line as a reconnection of degree $\nu_{\rm rec}$ with $\nu_{\rm rec}/2$ sheets and identical outer boundary conditions ($\alpha=1$).

In rational and free CFTs, local-quench entanglement dynamics often admit a quasiparticle picture~\cite{Calabrese:2007mtj,Asplund:2013zba,Nozaki:2014hna,He:2014mwa}, while joining quenches also rebuild vacuum entanglement across the newly coupled half-lines, generating logarithmic growth $\sim\frac{c}{3}\log t$ on top of ballistic front transport~\cite{EislerPeschel2007,Calabrese:2007mtj,Stephan:2011kcw,Kusuki:2017jxh,Caputa:2019avh,Wen:2015qwa}. In holographic CFTs, heavy local excitations~\cite{Asplund:2014coa,Kusuki:2017jxh,Kudler-Flam:2020xwh} and joining/splitting quenches~\cite{Asplund:2013zba,Shimaji:2018czt} are controlled by competing extremal saddles and sharp mutual-information transitions rather than independent quasiparticle pairs.

In a pure half-line boundary quench~\cite{Vasseur:2014dla,Bajnok:2026fll,Fossati:2026bcc}, a BCC operator changes the boundary condition from $a$ to $b$: an equal-$g$ insertion produces a transient entanglement pulse along the light cone, while an unequal-$g$ insertion leaves a persistent boundary-entropy shift $\log(g_b/g_a)$. A join removes the boundary. We therefore subtract the entropy of a homogeneous join to isolate the BCC contribution. For opposite fixed spins in the Ising model, the resulting plateau is consistent with the pulse height reported numerically in Ref.~\cite{Fossati:2026bcc}. When one boundary is fixed and the other is free, the two banks initially differ, but the asymmetry disappears after the front leaves the interval.

Section~\ref{sec:wedge-proposal} compares the Ising and holographic joins, while Sec.~\ref{sec:multi-sheet-proposal} follows correlations across reconnected sheets in the free Dirac and holographic theories. Appendices~\ref{app:ising-renyi2}--\ref{app:ewcs} give the replica and bulk calculations.

\section{Joining quench with distinct boundary conditions}
\label{sec:wedge-proposal}

\subsection{Ising and holographic boundary conditions}
\label{sec:bcc-cusp}
In the critical Ising CFT ($c=1/2$), the three elementary conformal boundary conditions are fixed spin $+$, fixed spin $-$, and free spin $f$ \cite{Cardy:1989ir}. Assigning boundary conditions $a$ and $b$ to the two slit banks places the BCC primary $\psi_{ab}$ and its adjoint at the slit tips; after mapping to the upper half-plane via \eqref{eq:single-joining-map}, they sit at $z=0$ and $z=\infty$ and prepare the lowest primary state in the $(a,b)$ strip sector~\cite{Cardy:1989ir,TaddiaXavierAlcarazSierra2013}. Up to spin flip and bank exchange, the four boundary pairs, their lowest open-channel primaries (identity $\mathbf{1}$, chiral Majorana fermion $\chi$, and boundary spin $\sigma$), and their Affleck--Ludwig $g$-factors~\cite{Affleck:1991tk} are summarized below:
\begin{center}
\small
\begin{tabular}{@{}lll@{}}
Pair & Lowest primary ($h$) & $(g_a,g_b)$ \\
\hline
$(+,+)$ & $\mathbf{1}\;(0)$ & $(1/\sqrt2,1/\sqrt2)$ \\
$(f,f)$ & $\mathbf{1}\;(0)$ & $(1,1)$ \\
$(+,-)$ & $\chi\;(1/2)$ & $(1/\sqrt2,1/\sqrt2)$ \\
$(+,f)$ & $\sigma\;(1/16)$ & $(1/\sqrt2,1)$
\end{tabular}
\end{center}

\begin{figure}[tbp]
\centering
\includegraphics[width=\linewidth]{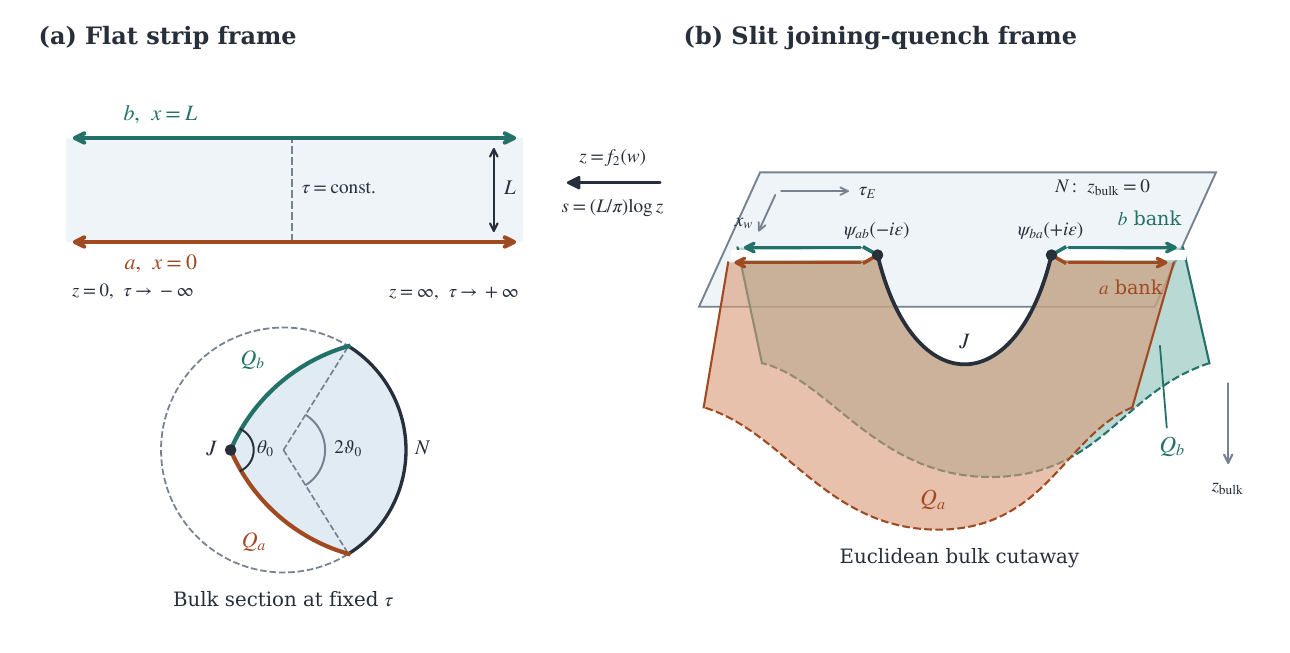}
\caption{The connected Euclidean saddle in two boundary conformal frames. (a) A fixed-$\tau$ bulk section in the flat strip frame. The asymptotic arc $N$ subtends $2\vartheta_0$ and the branes meet at angle $\theta_0$. (b) Euclidean slit-frame cutaway in the bulk-depth view of Ref.~\cite{Shimaji:2018czt}. The slit banks lie on $N$ at $z_{\rm bulk}=0$. Their EOW branes meet along $J$ below the joining gap. The junction ends at the two BCC insertions at $w=\pm\ii\epsilon$. The brane profiles are schematic, with dashed lower curves indicating where the branes are truncated in bulk depth.}
\label{fig:bcc-holographic-frames}
\end{figure}

In our holographic analysis, we work within the bottom-up $\mathrm{AdS}_3/\mathrm{BCFT}_2$ saddle ($c\gg 1$), where each conformal boundary condition $a$ with boundary entropy $\log g_a$ is dual to an end-of-the-world (EOW) brane $Q_a$ of tension $T_a$ \cite{Takayanagi:2011zk}. References~\cite{Geng:2021iyq,Miyaji:2022dna,Biswas:2022xfw} generalize this framework to include brane junctions dual to BCC insertions by adding a Hayward corner term \cite{Hayward:1993my} and a joint coupling $m_{ab}$ along $J=Q_a\cap Q_b$ (see Appendix~\ref{app:holo-bcc-geometry} for details). Introducing the dimensionless brane tensions $\mathcal T_i=\ell T_i$ ($|\mathcal T_i|<1$, with $\ell$ the $\mathrm{AdS}_3$ radius), the individual boundary entropies obey \eqref{eq:bcc-g-tension} and the interior junction angle $\theta_0=\pi-8\pi G_N m_{ab}$ obeys \eqref{eq:bcc-junction-angle} at leading large-$c$ order ($c=3\ell/(2G_N)$) \cite{Miyaji:2022dna},
\be
\log g_i=\frac{c}{6}\operatorname{arctanh}\mathcal T_i,
\qquad
\eta_i=\frac{6\log g_i}{c}=\operatorname{arctanh}\mathcal T_i,
\label{eq:bcc-g-tension}
\ee
and
\be
\cos\theta_0
=\sqrt{(1-\mathcal T_a^2)(1-\mathcal T_b^2)}\cos(2\vartheta_0)-\mathcal T_a\mathcal T_b,
\label{eq:bcc-junction-angle}
\ee
where $2\vartheta_0=\pi\alpha$ is the global angular width of the asymptotic boundary $N$ in the flat strip frame $s=(L/\pi)\log z$ (Fig.~\ref{fig:bcc-holographic-frames}(a)). The renormalized strip ground-state energy gives the leading large-$c$ BCC conformal weight \cite{Miyaji:2022dna}
\be
h_{ab}^{\rm hol}=\frac{L}{\pi}(E_{ab}^{\rm hol}-E_{aa})
=\frac{c}{24}\left[1-\left(\frac{2\vartheta_0}{\pi}\right)^2\right].
\label{eq:bcc-dimension-holographic}
\ee
Throughout our holographic analysis we restrict to the regime $0<\alpha=2\vartheta_0/\pi<1$ ($0<h_{ab}^{\rm hol}/c<1/24$), with $\alpha=1$ corresponding to the smooth single-brane reference. Outside this range, the EOW branes can self-intersect~\cite{Miyaji:2022dna,Biswas:2022xfw}. Equal tensions do not imply $h_{ab}^{\rm hol}=0$: for $m_{ab}>0$, \eqref{eq:bcc-junction-angle} gives $\alpha<1$ even when $\mathcal T_a=\mathcal T_b$, analogous to the equal-$g$ Ising $(+,-)$ setup, while unequal tensions ($\mathcal T_a\neq\mathcal T_b$) necessarily require $m_{ab}>0$.

The conformal transformation to the slit frame extends into the bulk via the Roberts map \cite{Roberts:2012aq} and yields the Euclidean geometry for the generalized joining quench shown in Fig.~\ref{fig:bcc-holographic-frames}(b). Real-time dynamics follow from the standard Wick rotation: the resulting metric takes the Ba\~nados form, while the EOW brane profiles in slit coordinates are algebraically involved \cite{Shimaji:2018czt}. Rather than working directly in the Ba\~nados chart, we evaluate all holographic entanglement observables in the simpler global strip geometry \eqref{eq:bcc-global-metric} by mapping boundary endpoints and UV cutoffs via the conformal transformation.

\subsection{Quench dynamics}
\label{sec:wedge-quench-dynamics}
We isolate the effect of changing one boundary condition by subtracting the entropy of the homogeneous join.

\subsubsection{Single-interval entanglement and R\'enyi entropy}
\label{sec:wedge-single-interval}
We consider a single finite interval $A=[x_1,x_2]$ to the right of the join ($0<x_1<x_2$) and define the R\'enyi and von Neumann entropies together with their excesses relative to a homogeneous reference join $(a,a)$ (fixed to $(+,+)$ throughout the Ising $(+,-)$ and $(+,f)$ joins below),
\begin{equation}
S_{A,n}^{\,ab}=\frac{1}{1-n}\log\Tr[(\rho_A^{ab})^n],
\qquad
\Delta S_{A,n}=S_{A,n}^{ab}-S_{A,n}^{aa},
\qquad
\Delta S_A=\lim_{n\to1}\Delta S_{A,n}.
\label{eq:ising-bcc-entropy-def}
\end{equation}
In the Ising CFT, we compute $\Delta S_{A,n}$ using the standard replica trick in the uniformized upper half-plane, where the narrow-slit limit reduces the correlator to known static excited-strip results~\cite{TaddiaXavierAlcarazSierra2013,Estienne:2021xzo,Estienne:2023mixed}; using a two-copy charged-cut method~\cite{Casini:2005rm,Casini:2009sr,Goldstein:2017bua,Capizzi:2020jed}, we also recover these results and obtain new closed-form expressions for the $(+,f)$ join. Mapping the strip correlators back to the slit frame gives the time-dependent profiles, which we then cross-check on finite critical Ising chains. In the holographic CFT, we evaluate the von Neumann entropy using Hubeny--Rangamani--Takayanagi (HRT) geodesics in global $\mathrm{AdS}_3$, whose competing channels correspond to heavy-light Virasoro vacuum blocks~\cite{Hubeny:2007xt,Fitzpatrick:2015zha,Sully:2020pza}.

\paragraph{Ising CFT: equal-$g$ $(+,-)$ join.}
\label{sec:ising-bcc-entanglement}
The $(+,-)$ join isolates the BCC contribution at vanishing boundary-entropy jump ($g_+=g_-$). In the corresponding boundary quench, Ref.~\cite{Fossati:2026bcc} observed a transient entanglement pulse along the light cone. Here we obtain the full crossing profile analytically, finding a plateau consistent with that numerical pulse and a reversed R\'enyi hierarchy.

Writing $w=x+\ii\tau_E$ and $\bar w=x-\ii\tau_E$ (with Lorentzian continuation $w\to x-t$ and $\bar w\to x+t$), the map $z=f_2(w)=\ii\sqrt{(w+\ii\epsilon)/(\ii\epsilon-w)}$ sends the BCC insertions to $0$ and $\infty$, while the interval endpoints $x=x_j$ map onto the unit circle at
\begin{equation}
z_j=e^{\ii\theta(x_j-t)},\qquad
\bar z_j=e^{-\ii\theta(x_j+t)},\qquad
\theta(x)=\frac{\pi}{2}-\arctan\frac{x}{\epsilon},
\label{eq:ising-bcc-twist-points}
\end{equation}
as in the ordinary joining quench \cite{Shimaji:2018czt}. Since $\theta(x)\in(0,\pi)$ decreases monotonically from $\pi$ to $0$, $z_j$ and $\bar z_j$ lie on the upper and lower unit semicircles, respectively. In the replica trick, the BCC insertions become $\mathcal B_n=\prod_{j=1}^n\chi_j$ at $z=0$ and $\mathcal B_n^\dagger$ at $z=\infty$, whereas the $(+,+)$ reference has no BCC insertions. The R\'enyi excess is therefore
\begin{equation}
e^{(1-n)\Delta S_{A,n}}=
\frac{
\big\langle\mathcal B_n^\dagger(\infty)
\mathcal T_n(z_1,\bar z_1)\widetilde{\mathcal T}_n(z_2,\bar z_2)
\mathcal B_n(0)\big\rangle_{\rm UHP}}
{
\big\langle\mathcal B_n^\dagger(\infty)\mathcal B_n(0)\big\rangle_{\rm UHP}
\big\langle\mathcal T_n(z_1,\bar z_1)
\widetilde{\mathcal T}_n(z_2,\bar z_2)\big\rangle_{++}}.
\label{eq:ising-bcc-replica-ratio}
\end{equation}
In the Ising CFT, each bulk twist splits into a chiral pair of opposite replica charges, $\mathcal T_n(z_1,\bar z_1)\to\sigma_n(z_1)\tilde\sigma_n(\bar z_1)$ and $\widetilde{\mathcal T}_n(z_2,\bar z_2)\to\tilde\sigma_n(z_2)\sigma_n(\bar z_2)$.

In the narrow-slit limit $\epsilon\to 0$, \eqref{eq:ising-bcc-replica-ratio} reduces differently in each time domain. Before entry ($t<x_1<x_2$), all four twist points approach $+1$ on the right ($-$) boundary; the BCC insertions decouple and the remaining $(-,-)$ correlator equals the $(+,+)$ reference by $\mathbb Z_2$ spin-flip symmetry, giving $\Delta S_{A,n}=o(1)$. After exit ($x_1<x_2<t$), the holomorphic pair $(z_1,z_2)\to -1$ and the mirror pair $(\bar z_2,\bar z_1)\to +1$ fuse independently to the identity, again giving $\Delta S_{A,n}=o(1)$.

\begin{figure}[!htbp]
  \centering
  \includegraphics[width=\linewidth]{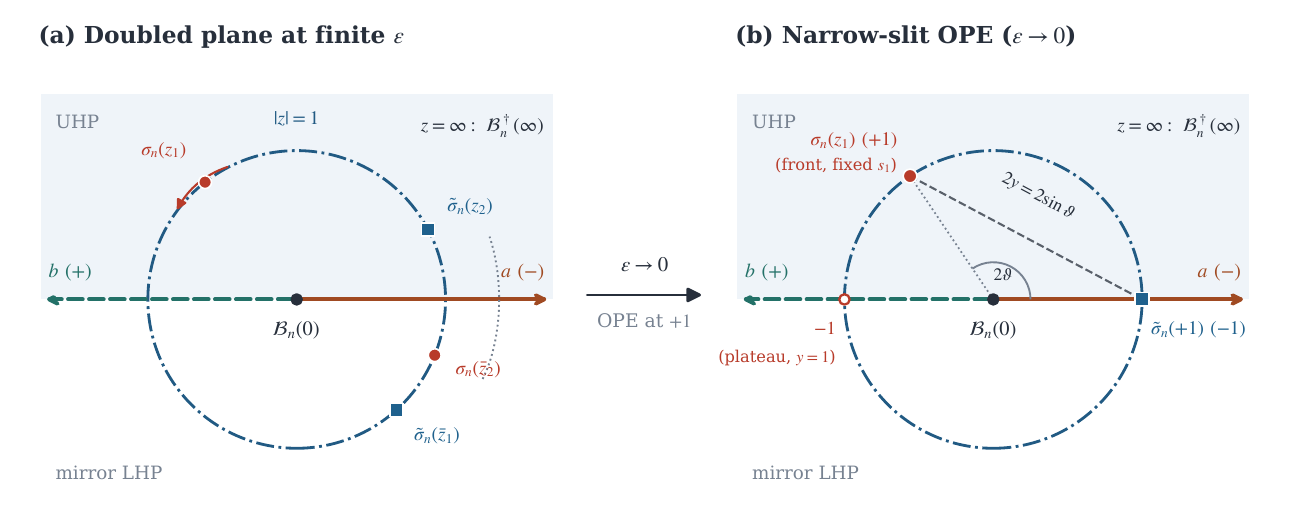}
  \caption{(a) At finite $\epsilon$ for $x_1<t<x_2$, the four chiral twists lie on $|z|=1$, with BCC insertions $\mathcal B_n(0)$ and $\mathcal B_n^\dagger(\infty)$. (b) As $\epsilon\to 0$, $(z_2,\bar z_2,\bar z_1)$ fuse at $+1$ into an effective anti-twist $\tilde\sigma_n(+1)$ of net charge $-1$. At fixed $s_1=(t-x_1)/\epsilon$ (entry front), $z_1$ remains at $2\vartheta=\frac{\pi}{2}+\arctan s_1$ (solid red dot, chord $2y=2\sin\vartheta$), whereas on the plateau ($t-x_1\gg\epsilon$ and $x_2-t\gg\epsilon$) it reaches $-1$.}
  \label{fig:ising-bcc-doubling-limit}
\end{figure}

Inside the crossing window ($x_1<t<x_2$), $z_1$ approaches $-1$ while $(z_2,\bar z_2,\bar z_1)$ coalesce at $+1$. At entry, with $s_1=(t-x_1)/\epsilon$ fixed, the three twists near $+1$ fuse into $\tilde\sigma_n(1)$ and $z_1=e^{2\ii\vartheta}$ remains on the semicircle (Fig.~\ref{fig:ising-bcc-doubling-limit}(b)). At exit, $z_2$ moves while $z_1$ approaches $-1$ and the two mirror twists approach $+1$. The mirror twists fuse to the identity. In both limits spin-flip symmetry cancels the local fusion factors against the $(+,+)$ reference. After rotating the surviving cut and exchanging its endpoints as needed, we obtain
\begin{equation}
e^{(1-n)\Delta S_{A,n}}
=\frac{\big\langle \mathcal B_n^\dagger(\infty)\,\sigma_n(e^{2\ii\vartheta})\,\tilde\sigma_n(1)\,\mathcal B_n(0)\big\rangle_{+-}}{\big\langle\mathcal B_n^\dagger(\infty)\mathcal B_n(0)\big\rangle\,\big\langle\sigma_n(e^{2\ii\vartheta})\tilde\sigma_n(1)\big\rangle_{++}}
+o(1)
\equiv F_\chi^{(n)}(y)+o(1),
\label{eq:ising-bcc-single-cut-ratio}
\end{equation}
where $y=\tfrac12|e^{2\ii\vartheta}-1|=|\sin\vartheta|$ is the half-chord between the two surviving twists.

Uniformizing the branch cut between the two surviving twists via
\begin{equation}
\zeta^n=\frac{z-e^{2\ii\vartheta}}{z-1}
\label{eq:ising-bcc-single-cut-cover}
\end{equation}
lifts $z=0,\infty$ to $e^{2\ii(\vartheta+\pi j)/n}$ and $e^{2\pi\ii j/n}$ ($j=0,\dots,n-1$), turning \eqref{eq:ising-bcc-single-cut-ratio} into a normalized $2n$-point Majorana correlator on the $\zeta$-plane. Wick contraction gives the static strip factor \cite{TaddiaXavierAlcarazSierra2013}
\begin{equation}
F_\chi^{(n)}(y)=
\left(\frac{2y}{n}\right)^n
\frac{\Gamma((1+n+n/y)/2)}{\Gamma((1-n+n/y)/2)},
\label{eq:ising-bcc-strip-factor}
\end{equation}
and hence
\begin{equation}
\Delta S_{A,n}=\frac{1}{1-n}\log F_\chi^{(n)}(y)+o(1),
\label{eq:ising-bcc-renyi-excess}
\end{equation}
for example $\Delta S_{A,2}=-\log(1-y^2/4)+o(1)$ and $\Delta S_{A,3}=-\frac12\log(1-4y^2/9)+o(1)$. Differentiating \eqref{eq:ising-bcc-strip-factor} directly at $n=1$ gives the von Neumann excess $\Delta S_A=\mathcal G(y)+o(1)$, with
\begin{equation}
\mathcal G(y)=-\left.\partial_n\log F_\chi^{(n)}(y)\right|_{n=1}
=-\log(2y)-\Psi\!\left(\frac{1}{2y}\right)-y,
\qquad \mathcal G(0)=0,
\label{eq:ising-bcc-entropy-function}
\end{equation}
where $\Psi$ is the digamma function, yielding the plateau height $\mathcal G(1)=\gamma_{\rm E}+\log 2-1\approx 0.27036$.

An alternative derivation of \eqref{eq:ising-bcc-strip-factor} and \eqref{eq:ising-bcc-entropy-function} uses a continuously charged cut in the doubled theory \cite{Casini:2005rm,Casini:2009sr,Goldstein:2017bua,Capizzi:2020jed}. This method avoids analytic continuation in $n$ and extends directly to the $(+,f)$ join. Doubling the Ising chain into a complex Dirac fermion $\psi=\frac{1}{\sqrt 2}(\chi_1+\ii\chi_2)\sim :e^{\ii\phi}:$ equips $\rho_A\otimes\rho_A$ with a continuous $U(1)$ charge $Q_A=\sum_j Q_j$. In the modular eigenbasis $\rho_A=\bigotimes_j[(1-p_j)|0\rangle_j\langle 0|_j+p_j|1\rangle_j\langle 1|_j]$, the four states of a doubled mode with occupation $p$ carry $Q_j\in\{0,0,+1,-1\}$ with weights $\{(1-p)^2,p^2,p(1-p),p(1-p)\}$, so the charged generating function factorizes as
\begin{equation}
D(\lambda)\equiv\Tr\!\left[(\rho_A\otimes\rho_A)e^{2\ii\lambda Q_A}\right]=\prod_j d_{p_j}(\lambda),
\qquad
d_p(\lambda)=1-4p(1-p)\sin^2\lambda.
\label{eq:ising-charged-gen-def}
\end{equation}
From the single-mode identities $p^n+(1-p)^n=\prod_{k>0}d_p(\pi k/n)$ ($k\in\{\frac{1-n}{2},\dots,\frac{n-1}{2}\}$) and $s(p)=-p\log p-(1-p)\log(1-p)=\int_0^\infty\frac{\log d_p(\ii u)}{2\sinh^2 u}\,\dd u$, multiplying or summing over all modular modes directly expresses both the R\'enyi traces and the von Neumann entropy in terms of $D(\lambda)$:
\begin{equation}
\Tr(\rho_A^n)=\prod_{k>0}D\!\left(\frac{\pi k}{n}\right),
\qquad
S_A=\sum_j s(p_j)=\int_0^\infty\frac{\log D(\ii u)}{2\sinh^2 u}\,\dd u.
\label{eq:ising-imag-charge-entropy}
\end{equation}

\begin{figure}[!htbp]
  \centering
  \includegraphics[width=\linewidth]{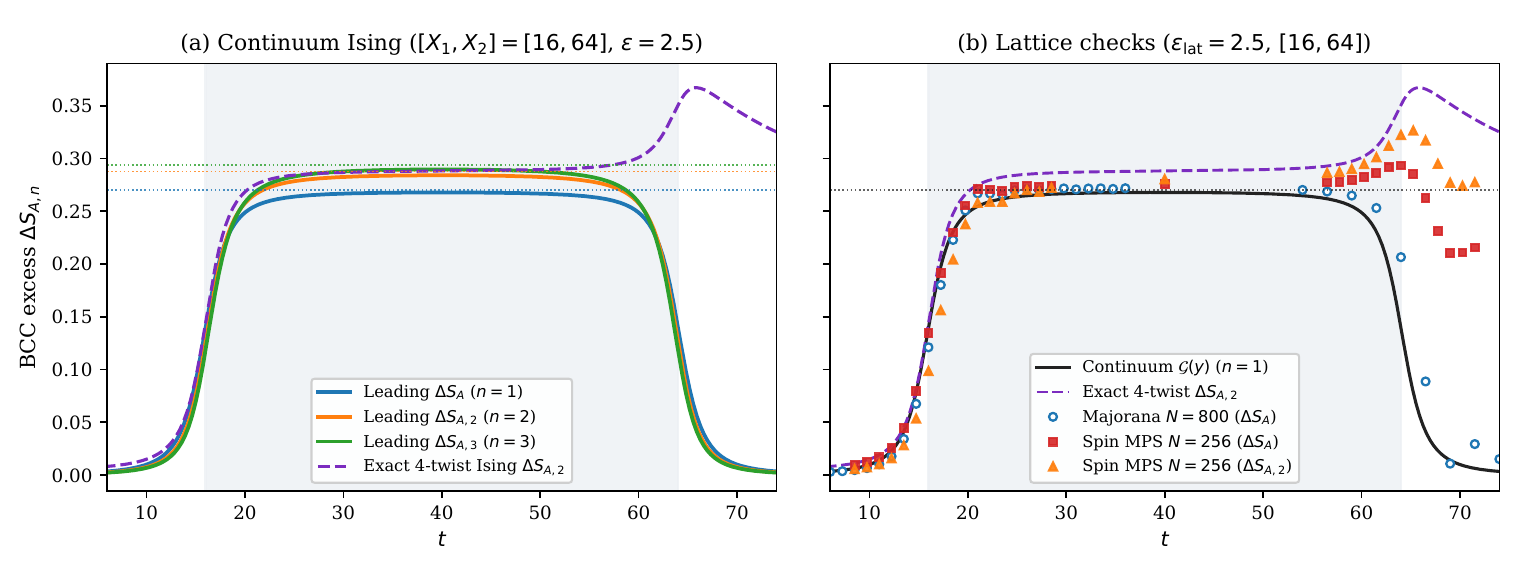}
  \caption{BCC entropy excess in the critical Ising joining quench on $[16,64]$ at $\epsilon=2.5$.
(a) Continuum curves comparing the leading narrow-slit profiles ($n=1,2,3$) with the exact finite-width four-twist spin-CFT result $\Delta S_{A,2}$ (dashed) \cite{Calabrese:2010he,Fagotti:2010yr,Coser:2015dvp} (Appendix~\ref{app:ising-renyi2}).
(b) Lattice checks comparing a fixed-total-parity Majorana sector at $N=800$ with matrix product state (MPS) calculations in the spin basis at $N=256$ ($\epsilon_{\rm lat}=2.5$). Near the exit front, both the exact finite-width $\Delta S_{A,2}$ curve and the spin MPS data exhibit an exit bump from the subleading $O(\epsilon^{1/4})$ spin-primary ($h_\sigma=1/16$) channel.}
\label{fig:ising-bcc-finite-interval}
\end{figure}

In the CFT, the generating function $D_{ab}(\lambda)=\langle\Phi_{ab}^{\otimes 2}|e^{2\ii\lambda Q_A}|\Phi_{ab}^{\otimes 2}\rangle$ is a single-plane expectation value in the doubled pure state $|\Phi_{ab}^{\otimes 2}\rangle$. In bosonization, $|\Phi_{++}^{\otimes 2}\rangle=|{\rm vac}\rangle$ is the unfolded chiral CFT vacuum, whereas $|\Phi_{+-}^{\otimes 2}\rangle\propto\chi_1(0)\chi_2(0)|{\rm vac}\rangle\propto\partial\phi(0)|{\rm vac}\rangle$ (with $\langle\Phi_{+-}^{\otimes 2}|\propto\langle{\rm vac}|\partial\phi(\infty)$). The operator $e^{2\ii\lambda Q_A}$ inserts $U(1)$ twist fields $V_{\pm\lambda/\pi}(e^{\pm\ii\vartheta})=:e^{\pm\ii(\lambda/\pi)\phi(e^{\pm\ii\vartheta})}:$ at the cut endpoints, and Wick's theorem on the normalized four-point ratio gives
\begin{equation}
\frac{D_{+-}(\lambda)}{D_{++}(\lambda)}=1-4\left(\frac{\lambda}{\pi}\right)^2 y^2.
\label{eq:ising-charged-det-pm}
\end{equation}
Substituting \eqref{eq:ising-charged-det-pm} into \eqref{eq:ising-imag-charge-entropy} reproduces $F_\chi^{(n)}(y)=\prod_{k>0}\big(1-\frac{4k^2}{n^2}y^2\big)$ in \eqref{eq:ising-bcc-strip-factor} and recovers \eqref{eq:ising-bcc-entropy-function}:
\begin{equation}
\mathcal G(y)=\int_0^\infty\frac{\log\big[1+4(u/\pi)^2y^2\big]}{2\sinh^2 u}\,\dd u
=-\log(2y)-\Psi\!\left(\frac{1}{2y}\right)-y.
\end{equation}
To obtain the real-time crossing profile in the narrow-slit limit, we substitute \eqref{eq:ising-bcc-twist-points} into $y=|\sin\vartheta|$ at the entry ($t=x_1+\epsilon s_1$) and exit ($t=x_2+\epsilon s_2$) fronts, giving
\begin{equation}
y_{\rm in}^2=\frac12\left(1+\frac{s_1}{\sqrt{1+s_1^2}}\right),
\qquad
y_{\rm out}^2=\frac12\left(1-\frac{s_2}{\sqrt{1+s_2^2}}\right).
\label{eq:ising-bcc-fronts}
\end{equation}
Inserting $y_{\rm in}$ and $y_{\rm out}$ into \eqref{eq:ising-bcc-renyi-excess} and \eqref{eq:ising-bcc-entropy-function} gives the resolved entry and exit profiles $\mathcal G(y_{\rm in})$ and $\mathcal G(y_{\rm out})$ (and analogously $\frac{1}{1-n}\log F_\chi^{(n)}(y_{\rm in/out})$ for $n\ge 2$), which interpolate smoothly between zero outside the crossing window and the plateau height $\mathcal G(1)$ inside $x_1<t<x_2$, as shown in Fig.~\ref{fig:ising-bcc-finite-interval}.

On the $(+,-)$ plateau, the usual R\'enyi ordering is reversed:
\begin{equation}
\Delta S_A\approx 0.27036 < \Delta S_{A,2}=\log\frac{4}{3}\approx 0.28768 < \Delta S_{A,3}=\frac{1}{2}\log\frac{9}{5}\approx 0.29389.\label{eq:rever}
\end{equation}
The excess increases strictly with $n$ at $y=1$, while the front tails obey the opposite ordering ($\Delta S_{A,n}\simeq \frac{n+1}{6n}y^2$, giving $\Delta S_A\simeq y^2/3$, $\Delta S_{A,2}\simeq y^2/4$, $\Delta S_{A,3}\simeq 2y^2/9$).\footnote{Setting $f(n)=\log F_\chi^{(n)}(1)=\log[(2/n)^n\Gamma(n+1/2)/\sqrt{\pi}]$, one finds $f''(n)=\Psi'(n+1/2)-1/n=\int_0^\infty e^{-nv}[v/(2\sinh(v/2))-1]\,\dd v<0$. Since $f(1)=0$, the plateau excess $-f(n)/(n-1)$ strictly increases with $n$.} This $n$-dependent plateau differs from the $n$-independent plateau $\log d_{\mathcal O}$ of a bulk RCFT operator quench, which would give zero for $d_\chi=1$ \cite{He:2014mwa,Kudler-Flam:2020xwh}. A similar reversal occurs for low-energy primary excitations on a circle as the interval grows to half the circumference \cite{Alcaraz:2011tn}. 

This reversal can arise even for a single fermionic mode. In the Gaussian basis, $S_n=\sum_k s_n(p_k)$ with $s_n(p)=(1-n)^{-1}\log[p^n+(1-p)^n]$. Adding an independent mode always produces a nonincreasing excess $s_n(\mu)$. Changing the occupation of an initially entangled mode from $0<p_0<1/2$ to $p=1/2$ maximizes its entropy at $s_n(1/2)=\log 2$. The resulting excess $\log 2-s_n(p_0)<\log 2$ increases with $n$ because the initial mode entropy decreases with the index. A $p=1/2$ mode appears on the $y=1$ plateau, where $d_p(\pi/2)=(1-2p)^2$ and $D_{+-}(\pi/2)/D_{++}(\pi/2)=1-y^2=0$.

We test these predictions on the critical transverse-field Ising chain,
\begin{equation}
 H=-\frac12\sum_{j=1}^{N-1}X_jX_{j+1}-\frac12\sum_{j=1}^N Z_j.
\end{equation}
Removing the central bond and pinning the two boundary spins prepares the $(+,+)$ and $(+,-)$ ground states, related by
\begin{equation}
 |\Omega_{+-}\rangle
   =\left(\prod_{j>N/2}Z_j\right)|\Omega_{++}\rangle.
 \label{eq:ising-half-chain-flip}
\end{equation}
We evolve both states with $e^{-\ii t H}e^{-\epsilon_{\rm lat}H}$. Both fixed-total-parity Majorana calculations ($N=800$) and MPS calculations in the spin basis ($N=256$) are consistent with the continuum plateau, front profiles, and reversed R\'enyi hierarchy (Fig.~\ref{fig:ising-bcc-finite-interval}). Near the exit front, the finite-width second-R\'enyi spin curve also exhibits a local enhancement from the subleading spin-primary channel in the operator product expansion (OPE) ($h_\sigma=1/16$, scaling as $O(\epsilon^{4h_\sigma})=O(\epsilon^{1/4})$), which is omitted from the leading narrow-slit analysis and absent in the fixed-parity Majorana sector.

\paragraph{Ising CFT: unequal-$g$ $(+,f)$ join.}
The mixed $(+,f)$ join introduces both a boundary-entropy difference $d_{f+}=\log(g_f/g_+)=\tfrac12\log 2$ and an asymmetry between the fixed ($+$) left bank and the free ($f$) right bank, which are no longer related by $\mathbb Z_2$ spin-flip symmetry. Consider the entropy excess $\Delta S_{A,n}=S_{A,n}^{+f}-S_{A,n}^{++}$ for an interval $A=[x_1,x_2]$ on the free right bank. Even before the front enters ($t<x_1$), when the four twist points cluster within $O(\epsilon)$ of $+1$ at finite cross-ratio $\xi=|z_{12}z_{\bar1\bar2}|/|z_{1\bar2}z_{2\bar1}|$ and the BCC insertions decouple, the entropy excess $\Delta S_{A,n}$ does not vanish but equals
\begin{equation}
H_n(\xi)\equiv S_{A,n}^{ff}-S_{A,n}^{++}
=\frac{1}{1-n}\log\frac{\big\langle\mathcal T_n(z_1,\bar z_1)\widetilde{\mathcal T}_n(z_2,\bar z_2)\big\rangle_{ff}}{\big\langle\mathcal T_n(z_1,\bar z_1)\widetilde{\mathcal T}_n(z_2,\bar z_2)\big\rangle_{++}}.
\label{eq:hn}
\end{equation}
At $n=2$, the annulus amplitude gives $H_2(\xi)=\log(1+\xi^{1/8})$ \cite{Estienne:2021xzo}; for general integer $n\ge 2$, the doubled four-twist ratio is expressed as a ratio of spin-structure sums of genus-$(n-1)$ Riemann theta functions \cite{Calabrese:2010he,Coser:2015dvp}, while its $n\to 1$ continuation $H_1(\xi)$ has no known closed form. There nevertheless exist universal and $n$-independent limits: $H_n(0)=0$ in the bulk OPE limit ($\xi\to 0$), and $H_n(1)=2d_{f+}=\log 2$ in the boundary OPE limit ($\xi\to 1$, i.e.\ $x_1\ll x_2$). The factor of $2$ arises because the two bulk twist operators fuse independently with their mirrors onto the boundary.

Near the entry front and inside the crossing window ($x_1\lesssim t<x_2$, with $t$ away from $x_2$), the three twists $(z_2,\bar z_2,\bar z_1)$ coalesce at $+1$ while $z_1$ moves along the upper unit semicircle. As a result, \eqref{eq:ising-bcc-replica-ratio} factorizes into the static $(+,f)$ single-cut strip factor \cite{TaddiaXavierAlcarazSierra2013,Estienne:2023mixed} times the same pre-entry factor \eqref{eq:hn}:
\begin{equation}
\begin{aligned}
e^{(1-n)\Delta S_{A,n}}
&=\frac{\big\langle \mathcal B_n^\dagger(\infty)\,\sigma_n(z_1)\,[\tilde\sigma_n(z_2)\sigma_n(\bar z_2)\tilde\sigma_n(\bar z_1)]\,\mathcal B_n(0)\big\rangle_{+f}}
{\big\langle \mathcal B_n^\dagger(\infty)\mathcal B_n(0)\big\rangle\,\big\langle \sigma_n(z_1)\,[\tilde\sigma_n(z_2)\sigma_n(\bar z_2)\tilde\sigma_n(\bar z_1)]\big\rangle_{++}}\\
&=
\underbrace{\frac{\langle \mathcal B_n^\dagger(\infty)\,\sigma_n(e^{2\ii\vartheta})\,\tilde\sigma_n(1)\,\mathcal B_n(0)\rangle_{+f}}{\langle\mathcal B_n^\dagger(\infty)\mathcal B_n(0)\rangle\,\langle\sigma_n(e^{2\ii\vartheta})\tilde\sigma_n(1)\rangle_{ff}}}_{F_{\sigma,f}^{(n)}(\vartheta)}
\times
\underbrace{\frac{\langle \sigma_n(z_1)\tilde\sigma_n(z_2)\sigma_n(\bar z_2)\tilde\sigma_n(\bar z_1)\rangle_{ff}}{\langle \sigma_n(z_1)\tilde\sigma_n(z_2)\sigma_n(\bar z_2)\tilde\sigma_n(\bar z_1)\rangle_{++}}}_{e^{(1-n)H_n(\xi)}}+o(1),
\end{aligned}
\end{equation}
where the second factor survives because $\xi(t)\to(x_2-x_1)(x_2-t)/[(x_2+t)(x_1+x_2)]$ remains finite and time-dependent during crossing. This approximation does not resolve the exit front. There $z_1\to-1$, the mirror points approach $+1$, and $z_2$ moves along the semicircle as $\xi(t)\to0$.

\begin{figure}[!htbp]
  \centering
  \includegraphics[width=\linewidth]{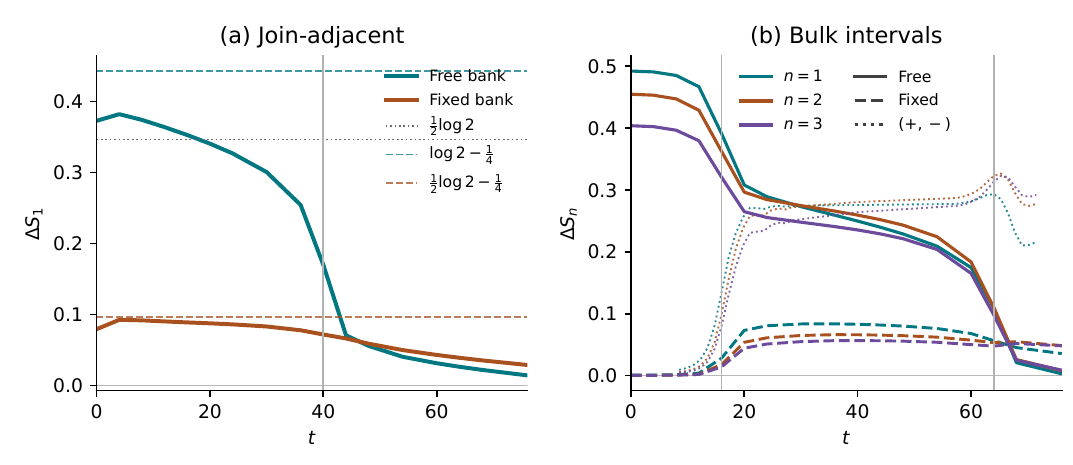}
  \caption{Spin entropies in the $(+,f)$ join relative to $(+,+)$
  at $N=256$, $\chi=64$, $\delta t=0.25$ and $\epsilon_{\rm lat}=2.5$. (a) Von Neumann excess on
  $[0,40]$ and $[-40,0]$. The dotted horizontal line marks
  $\log(g_f/g_+)=\frac12\log 2$, while the dashed horizontal lines mark the continuum reference values $\log 2-\frac14$ (free bank) and $\frac12\log 2-\frac14$ (fixed bank). (b) The first three entropy excesses on
  $[16,64]$ (solid) and $[-64,-16]$ (dashed). Dotted curves show
  the $(+,-)$ spin results at the same slit width. Vertical
  lines mark the continuum front times.}
  \label{fig:ising-bcc-plus-free}
\end{figure}

We evaluate $F_{\sigma,f}^{(n)}(\vartheta)$ using the same two-copy charged cut \eqref{eq:ising-imag-charge-entropy} introduced above. In the doubled free-boson representation, the BCC primary $\sigma$ ($h_\sigma=1/16$) lifts to the $h=1/8$ vertex operators $V_{\pm 1/2}=:e^{\pm\ii\phi/2}:$, and the fixed boundary condition projects onto the charge-even combination $|\Phi_{+f}^{\otimes 2}\rangle\propto[V_{+1/2}(0)+V_{-1/2}(0)]|{\rm vac}\rangle$. Contracting this state with the same $U(1)$ twist fields gives $\cos[(\pi-\vartheta)\lambda/\pi]$.\footnote{Recall that $\big\langle\prod_{j=1}^N V_{q_j}(z_j)\big\rangle=\delta_{\sum_j q_j,0}\prod_{1\le i<j\le N}(z_i-z_j)^{q_i q_j}$.} Normalizing by the free-bank $(f,f)$ reference factor $\cos\lambda$ yields
\begin{equation}
\frac{D_{+f}(\lambda)}{D_{ff}(\lambda)}=\frac{\cos[(\pi-\vartheta)\lambda/\pi]}{\cos\lambda}.
\label{eq:ising-charged-det-pf}
\end{equation}
Substituting \eqref{eq:ising-charged-det-pf} into \eqref{eq:ising-imag-charge-entropy} gives
\begin{equation}
F_{\sigma,f}^{(n)}(\vartheta)=\prod_{k>0}\frac{\cos[k(\pi-\vartheta)/n]}{\cos(\pi k/n)},
\qquad k\in\left\{-\frac{n-1}{2},\ldots,\frac{n-1}{2}\right\},
\label{eq:ising-plus-free-strip-factor}
\end{equation}
which reproduces the exact orbifold results $F_{\sigma,f}^{(2)}(\vartheta)=\sqrt{2}\cos[(\pi-\vartheta)/4]$ and $F_{\sigma,f}^{(3)}(\vartheta)=2\cos[(\pi-\vartheta)/3]$ \cite{TaddiaXavierAlcarazSierra2013,Estienne:2023mixed}. Near the entry front, the R\'enyi excess is therefore
\begin{equation}
\Delta S_{A,n}(\vartheta,\xi)=\frac{1}{1-n}\log F_{\sigma,f}^{(n)}(\vartheta)+H_n(\xi(t))+o(1),
\end{equation}
while applying \eqref{eq:ising-imag-charge-entropy} gives the $n\to 1$ von Neumann excess
\begin{equation}
\Delta S_A(\vartheta,\xi)=\int_0^\infty\frac{\log\cosh[(\pi-\vartheta)u/\pi]}{2\sinh^2 u}\,\dd u-d_{f+}+H_1(\xi(t))+o(1).
\end{equation}
Because $H_n(\xi(t))$ decreases monotonically toward $0$ across $x_1<t<x_2$, $\Delta S_{A,n}$ has no constant plateau in general. In the boundary OPE limit $\xi\to 1$ away from the entry front (e.g.\ for a join-adjacent interval $x_1=0$ at early times $\epsilon\ll t\ll x_2$), where $\vartheta=\pi/2$ and $H_n(1)=2d_{f+}$, we obtain
\begin{equation}
\Delta S_{A,n}\!\left(\frac{\pi}{2},1\right)=\frac{1}{1-n}\log F_{\sigma,f}^{(n)}\!\left(\frac{\pi}{2}\right)+2d_{f+},
\end{equation}
with $\Delta S_A(\frac{\pi}{2},1)=\log 2-\tfrac14\approx 0.44315$, $\Delta S_{A,2}(\frac{\pi}{2},1)\approx 0.42575$, and $\Delta S_{A,3}(\frac{\pi}{2},1)\approx 0.41849$. The $(+,f)$ excess therefore exhibits normal R\'enyi ordering for $n=1,2,3$ in the boundary OPE limit, in contrast to the $(+,-)$ join. Toward the bulk OPE limit $\xi(t)\to 0$ near the exit front, however, the leading spin-primary contribution to $H_n(\xi)$ increases with $n$, which drives a crossover to reversed R\'enyi ordering near and after exit (Fig.~\ref{fig:ising-bcc-plus-free}(b)).

After the front exits ($t>x_2$), the holomorphic and mirror pairs separate with $\xi\to 0$, and $A$ returns to the full-line vacuum entropy ($\Delta S_{A,n}=o(1)$). Unlike a pure half-line boundary quench, where the surviving physical boundary leaves the shift permanently, joining removes the physical boundary and erases the initial bank asymmetry. Real-time spin-chain MPS calculations are consistent with this picture across both banks (Fig.~\ref{fig:ising-bcc-plus-free}): the join-adjacent intervals $[0,40]$ and $[-40,0]$ start with a larger excess on the free bank that disappears after exit at $t=40$, while the bulk intervals $[16,64]$ and $[-64,-16]$ already distinguish the two banks before entry and interpolate smoothly across the fronts.

\begin{figure}[!htbp]
  \centering
  \includegraphics[width=0.92\linewidth]{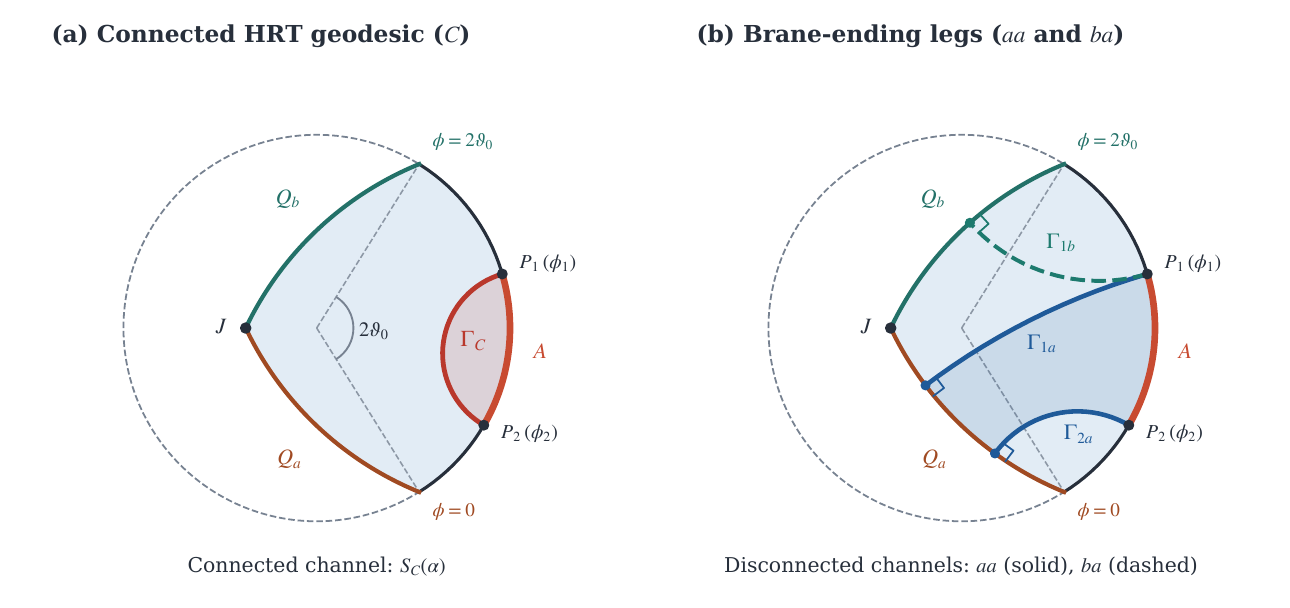}
  \caption{Spatial projection of the competing HRT surfaces for $A=[x_1,x_2]$ in the global $\mathrm{AdS}_3$ strip wedge of opening $2\vartheta_0=\pi\alpha$.}
  \label{fig:holo-bcc-global-rt}
\end{figure}

\paragraph{Holographic BCFT.}
\label{sec:holographic-bcc-field-entropy}
For a holographic BCFT, we compute the entanglement entropy using the covariant HRT prescription \cite{Hubeny:2007xt}. The competing HRT surfaces are most easily visualized and evaluated in the dual Lorentzian global $\mathrm{AdS}_3$ strip wedge of angular width $2\vartheta_0=\pi\alpha$, where $\alpha=\sqrt{1-24h_{ab}/c}\in(0,1]$ and $\alpha=1$ is the smooth single-brane reference (Fig.~\ref{fig:holo-bcc-global-rt}).

Using the joining map $z=f_2(w)$, we first transform the Lorentzian endpoints $(x_j,t)$ in the original slit geometry to $z_j=e^{\ii\varphi_j^-}$ on the upper unit semicircle and $\bar z_j=e^{-\ii\varphi_j^+}$ on the lower unit semicircle, where $\varphi_j^\pm=\theta(x_j\pm t)$ are the same as in \eqref{eq:ising-bcc-twist-points}. We then rescale the strip angle by $\alpha$ via $Z=z^\alpha$ so that the wedge spans $2\vartheta_0$, sending the boundary null coordinates of endpoint $P_j$ to $\phi_j+T_j=\alpha\varphi_j^-$ and $\phi_j-T_j=\alpha\varphi_j^+$. Defining
\begin{equation}
\begin{aligned}
 \varphi_j^\pm &= \frac{\pi}{2}-\arctan\frac{x_j\pm t}{\epsilon},
 &\quad \Theta_j &=\frac{\varphi_j^-+\varphi_j^+}{2},\\
 d_\pm &=\frac{\varphi_1^\pm-\varphi_2^\pm}{2},
 & \mathcal J_j &=|f_2'(x_j-t)f_2'(x_j+t)|^{1/2},
\end{aligned}
\label{eq:holo-bcc-entropy-kinematics}
\end{equation}
each endpoint $P_j$ thus sits at global spatial angle $\phi_j=\alpha\Theta_j\in(0,2\vartheta_0)$ and global time $T_j=\frac{\alpha}{2}(\varphi_j^--\varphi_j^+)$, with rescaled UV cutoff $\delta_j=\alpha\delta\mathcal J_j$. Geometrically, $\phi_j=\alpha\Theta_j$ and $2\vartheta_0-\phi_j=\alpha(\pi-\Theta_j)$ measure the angular distances from $P_j$ to $Q_a$ and $Q_b$, while $\alpha d_\pm=\frac{1}{2}\alpha(\varphi_1^\pm-\varphi_2^\pm)=\frac{1}{2}[(\phi_1-\phi_2)\mp(T_1-T_2)]$ are the left- and right-moving null half-separations between $P_1$ and $P_2$. In general $T_1\neq T_2$. The HRT entropy minimizes over the connected geodesic $\Gamma_C$ bridging $P_1$ and $P_2$ and the disconnected legs $\Gamma_{ji}$ terminating orthogonally on $Q_a$ or $Q_b$ (Fig.~\ref{fig:holo-bcc-global-rt}).

In the bulk formulas we label the branes on the right and left by $Q_a$ and $Q_b$, respectively. At equal boundary entropy ($g_a=g_b=g$), both legs of the right-bank interval terminate on $Q_a$ since $0<\phi_j<\vartheta_0$ makes $Q_a$ strictly nearer than $Q_b$, giving the connected and disconnected entropies
\begin{equation}
\begin{aligned}
 S_C(\alpha)&=\frac{c}{6}\log
 \frac{4\sin(\alpha d_-)\sin(\alpha d_+)}
 {\alpha^2\delta^2\mathcal J_1\mathcal J_2},\\
 S_{\rm leg}(\alpha)&=\frac{c}{6}\log
 \frac{4\sin(\alpha\Theta_1)\sin(\alpha\Theta_2)}
 {\alpha^2\delta^2\mathcal J_1\mathcal J_2}+2\log g,
\end{aligned}
\label{eq:holo-bcc-entropy-channels}
\end{equation}
with $S_A(\alpha)=\min(S_C,S_{\rm leg})$. On the CFT side, the same two channels are reproduced by the connected and boundary-channel heavy-light Virasoro vacuum blocks after uniformizing $\langle T(z)\rangle=h_{ab}/z^2$ via $Z=z^\alpha$ \cite{Fitzpatrick:2015zha,Sully:2020pza}. Introducing the function
\begin{equation}
 \mathcal{B}_\alpha(q)=\frac{c}{6}\log \frac{\sin(\alpha q)}{\alpha\sin q},\qquad \mathcal{B}_\alpha(0)=0,
 \label{eq:holo-bcc-shift-fn}
\end{equation}
the excess can be written as $S_C(\alpha)-S_C(1)=\mathcal{B}_\alpha(d_-)+\mathcal{B}_\alpha(d_+)$ and $S_{\rm leg}(\alpha)-S_{\rm leg}(1)=\mathcal{B}_\alpha(\Theta_1)+\mathcal{B}_\alpha(\Theta_2)$.

In the narrow-slit limit $\epsilon\to 0$, $\varphi_{1,2}^+=O(\epsilon)\to 0$ for all $t>0$, while $\varphi_{1,2}^-$ and $(d_-,d_+,\Theta_1,\Theta_2)$ approach
\begin{align}
(\varphi_1^-,\varphi_2^-)&\longrightarrow
\begin{cases}
 (0,\,0), & t<x_1,\\
 (\pi,\,0), & x_1<t<x_2,\\
 (\pi,\,\pi), & t>x_2,
\end{cases}
\\
(d_-,d_+,\Theta_1,\Theta_2)&\longrightarrow
\begin{cases}
 (0,0,0,0), & t<x_1,\\
 (\frac{\pi}{2},0,\frac{\pi}{2},0), & x_1<t<x_2,\\
 (0,0,\frac{\pi}{2},\frac{\pi}{2}), & t>x_2,
\end{cases}
\end{align}
up to $O(\epsilon)$ corrections. The BCC excess $\Delta S_A=S_A(\alpha)-S_A(1)$ therefore yields the front-window plateau
\begin{equation}
 \Delta S_A(t)=\mathcal{B}_\alpha(\pi/2)\,\mathbf 1_{x_1<t<x_2}+o(1)
 =\frac{c}{6}\log\!\left(\frac{\sin(\pi\alpha/2)}{\alpha}\right)
 \mathbf 1_{x_1<t<x_2}+o(1),
\label{eq:holo-bcc-entropy-sharp}
\end{equation}
where $\mathbf 1_{x_1<t<x_2}$ equals $1$ for $x_1<t<x_2$ and $0$ otherwise. At the entry front ($t=x_1+\epsilon s_1$), both $d_-$ and $\Theta_1$ approach $q=\pi/4+\tfrac12\arctan s_1$, giving $\mathcal{B}_\alpha(q)$ in both channels. At the exit front ($t=x_2+\epsilon s_2$), $d_+=O(\epsilon)$ while $\Theta_{1,2}=O(1)$, so $S_C$ dominates and yields $\mathcal{B}_\alpha(q)$ at $q=\pi/4-\tfrac12\arctan s_2$. Thus, at equal boundary entropy, the single-interval von Neumann excess exhibits the same front-window plateau structure in both the Ising CFT and $\mathrm{AdS}_3/\mathrm{BCFT}_2$, even though the front profiles are given by $\mathcal{G}(y)$ and $\mathcal{B}_\alpha(q)$, respectively.

At equal tension, the entropy difference reads
\begin{equation}
S_{\rm leg}-S_C=\frac{c}{3}\big[\eta-\eta_*(t;\alpha)\big],
\qquad
\eta_*(t;\alpha)=\frac12\log\frac{\sin(\alpha d_-)\sin(\alpha d_+)}{\sin(\alpha\Theta_1)\sin(\alpha\Theta_2)},
\end{equation}
where $\eta=6\log g/c$, so the disconnected $aa$ phase dominates whenever $\eta<\eta_*(t;\alpha)$. In the narrow-slit limit, $\eta_*(t;\alpha)$ reduces to the static half-line threshold $\frac12\log[(x_2-x_1)^2/(4x_1x_2)]$ for $t<x_1$ and decreases monotonically as $\frac12\log[(x_2-x_1)(x_2-t)/(2x_2(x_1+t))]$ across $x_1<t<x_2$ toward $-\infty$; an interval starting in the $aa$ phase thus undergoes a dynamical $aa\to C$ transition inside the crossing window and remains connected after exit ($t>x_2$).

\begin{figure}[!htbp]
  \centering
  \includegraphics[width=0.94\linewidth]{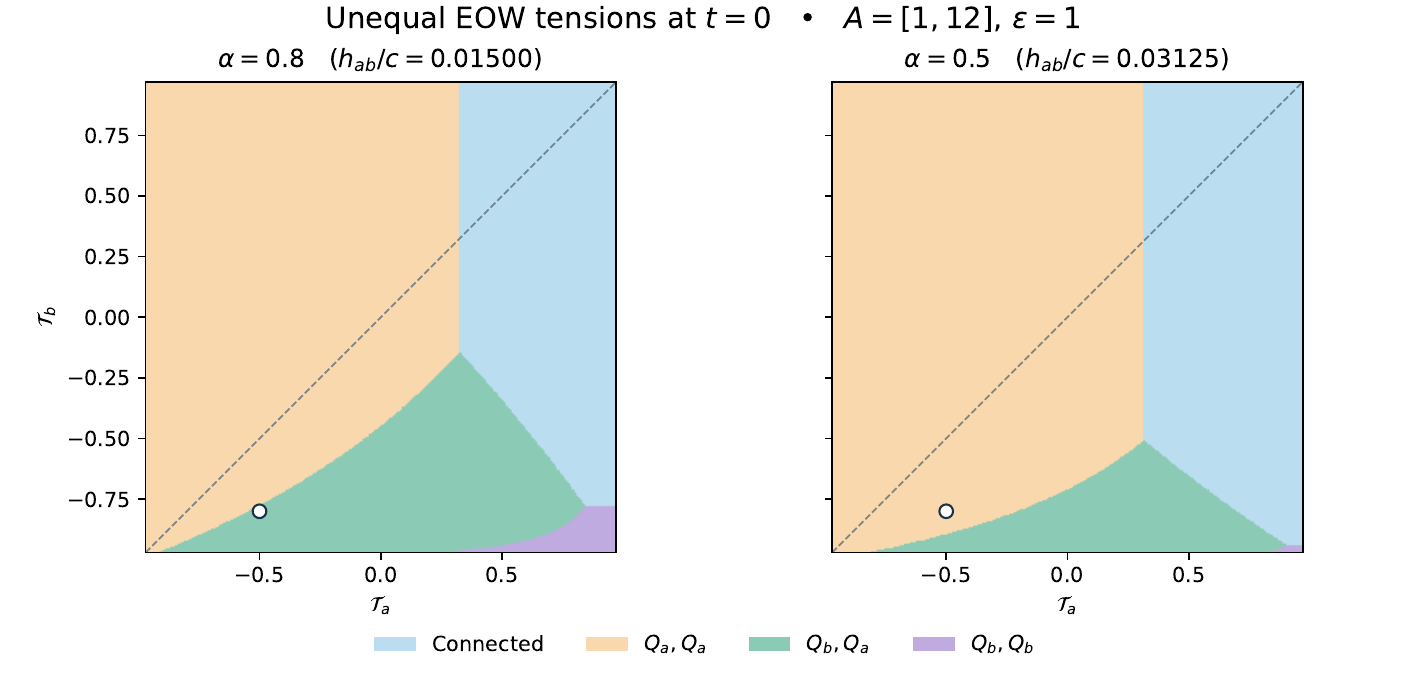}
  \caption{Static ($t=0$) phase diagrams for unequal tensions, with
  $[x_1,x_2]=[1,12]$ and $\epsilon=1$. Here $ba$ denotes the disconnected saddle with the left endpoint $x_1$ terminating on $Q_b$ and the right endpoint $x_2$ on $Q_a$ (and analogously for $aa,bb$). The dashed line marks equal tensions. At the white point $(\mathcal T_a,\mathcal T_b)=(-0.5,-0.8)$, increasing $h_{ab}/c$ from $0.015$ to $0.03125$ switches the dominant saddle from $ba$ to $aa$.}
  \label{fig:holo-bcc-unequal-phase}
\end{figure}

At unequal tensions ($\eta_a\neq\eta_b$), each endpoint can terminate orthogonally on either $Q_a$ or $Q_b$, so the connected geodesic competes with the disconnected brane-ending saddles, yielding four static phases ($C$, $aa$, $ba$, $bb$). At fixed tensions $(\mathcal T_a,\mathcal T_b)$, varying $h_{ab}/c$ alone shifts the opening $2\vartheta_0$ and drives phase transitions, as shown in Fig.~\ref{fig:holo-bcc-unequal-phase}. No junction-ending saddle~\cite{Miyaji:2022dna} was found to dominate in the admissible parameter regimes examined.

\subsubsection{Mutual information}
\label{sec:wedge-mutual-information}
Ordinary joining quenches already exhibit nontrivial two-window mutual information~\cite{Asplund:2013zba,Kudler-Flam:2020url,Ebner:2026dpt}. Consider two intervals on opposite sides of the join, $L=[-b_L,-a_L]$ and $R=[a_R,b_R]$ ($0<a_j<b_j$). The mutual information and its BCC excess are defined as
\begin{equation}
I(L:R)=S_L+S_R-S_{L\cup R},
\qquad
\Delta I=\Delta S_L+\Delta S_R-\Delta S_{L\cup R}.
\end{equation}
The only additional entropy needed is $S_{L\cup R}$, which in general requires either higher-genus CFT correlators or lattice simulations. In the narrow-slit limit for asymmetric intervals, however, $\Delta I$ reduces directly to the single-interval kernels $\mathcal G(y)$ and $\mathcal{B}_\alpha(q)$.

\begin{figure}[!htbp]
  \centering
  \includegraphics[width=0.98\linewidth]{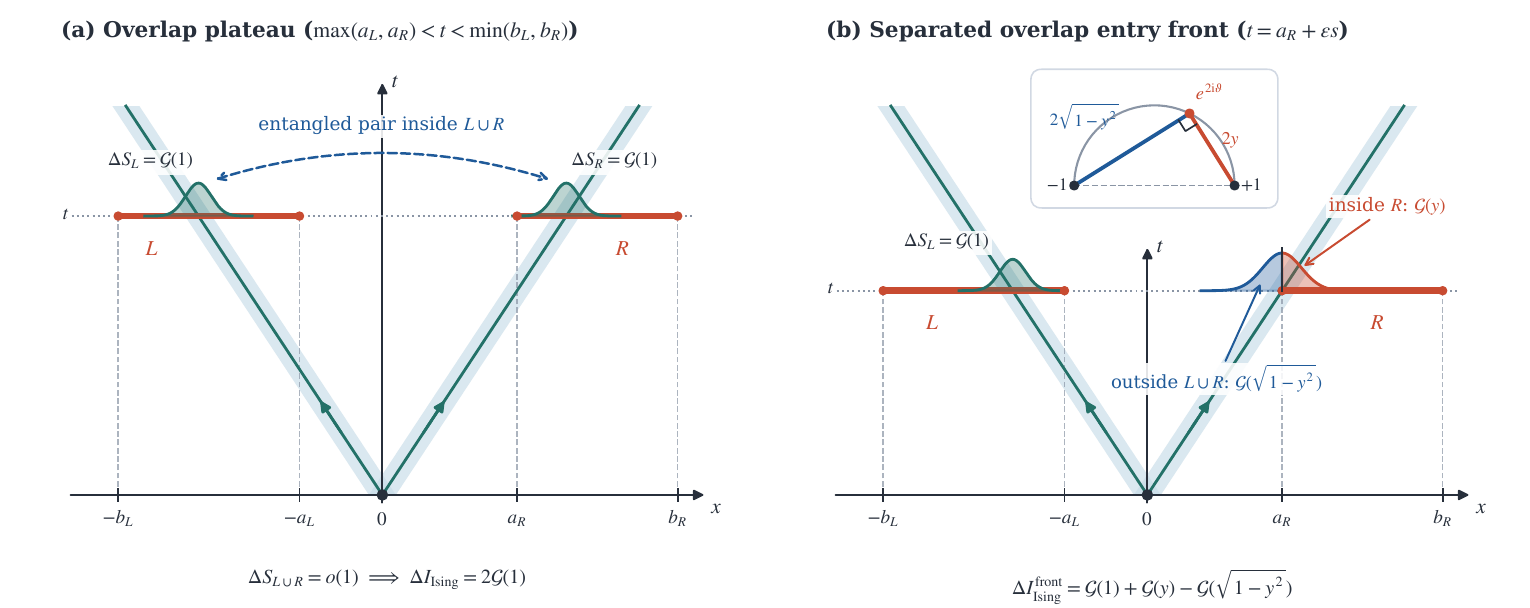}
  \caption{Ballistic front geometry for the equal-$g$ Ising $(+,-)$ mutual-information excess between $L=[-b_L,-a_L]$ and $R=[a_R,b_R]$.}
  \label{fig:ising-mi-quasiparticle}
\end{figure}

\begin{figure}[!htbp]
  \centering
  \includegraphics[width=\linewidth]{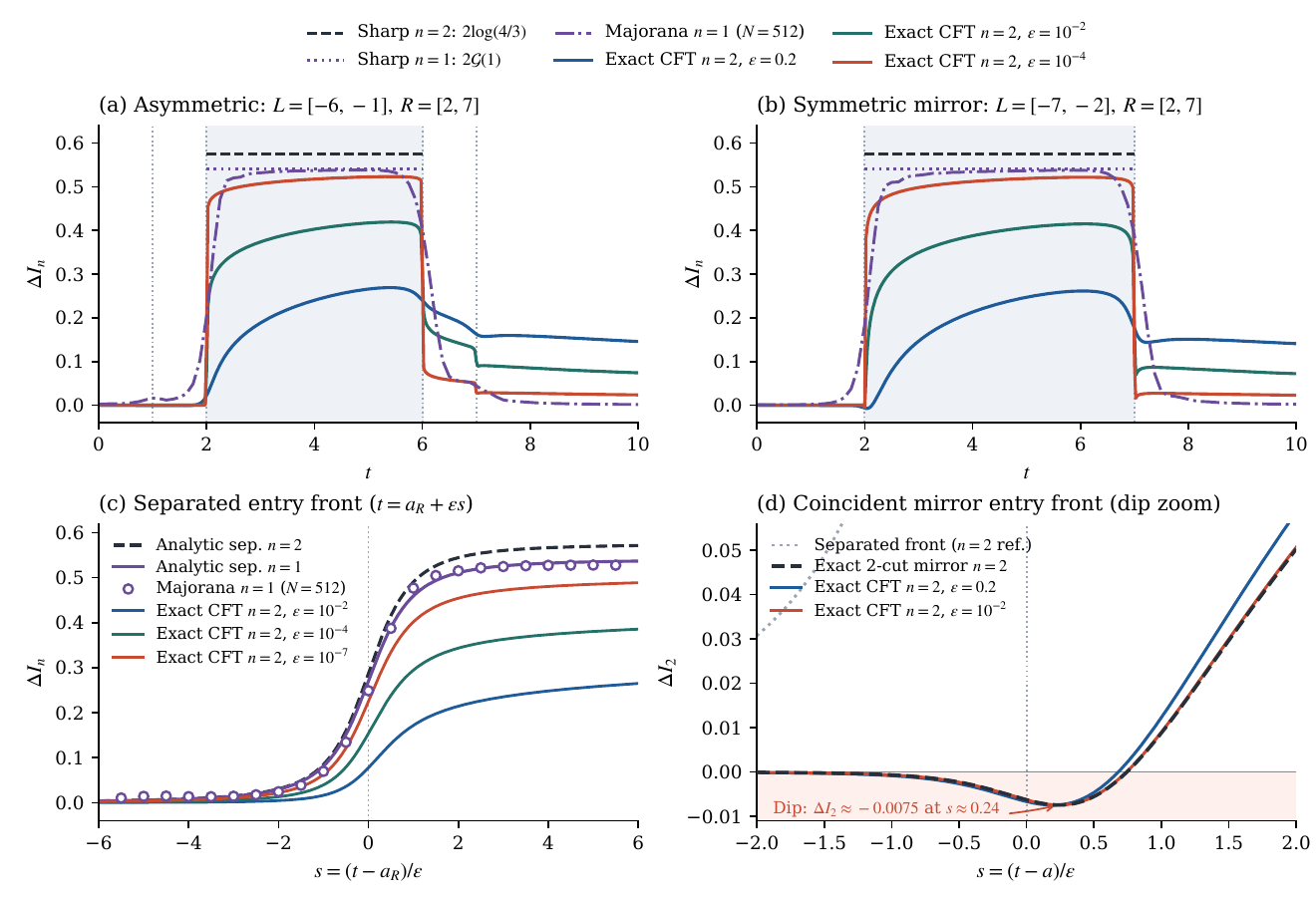}
  \caption{Ising $(+,-)$ mutual-information excess comparing narrow-slit asymptotics (``Sharp''/``Analytic'') with finite-$\epsilon$ spin-CFT $\Delta I_2$ from the hyperelliptic spin-structure sum (Appendix~\ref{app:ising-renyi2}) and fixed-total-parity Majorana lattice data at $N=512$ ($n=1$). (a) Asymmetric intervals $L=[-6,-1]$, $R=[2,7]$ and (b) symmetric mirror intervals $L=[-7,-2]$, $R=[2,7]$ with shaded overlap windows: finite-$\epsilon$ $\Delta I_2$ curves converge slowly as $O(\epsilon^{1/8})$ toward $2\log(4/3)$, while the Majorana $n=1$ curve tracks $2\mathcal G(1)$. (c) Separated entry front $t=a_R+\epsilon s$, showing agreement with the single-cut $n=1,2$ profiles. (d) Zoom of the coincident mirror entry front $t=a+\epsilon s$, where finite-$\epsilon$ $\Delta I_2$ curves collapse onto the two-cut mirror limit with a shallow dip ($\Delta I_2\approx -0.0075$ at $s\approx 0.24$).}
  \label{fig:ising-mi-comparison}
\end{figure}

\paragraph{Ising mutual information.}
We focus on the equal-boundary-entropy $(+,-)$ join. As in Sec.~\ref{sec:wedge-single-interval} and Fig.~\ref{fig:ising-bcc-doubling-limit}, in the narrow-slit limit the eight chiral twist operators of $L\cup R$ coalesce at $\pm 1$ on the unit circle away from the fronts. When neither window is active, the twist operators fuse to the identity, giving $\Delta S_{L\cup R}=o(1)$ and $\Delta I=o(1)$. When only one window is active, the inactive window's twist operators fuse to the identity, leaving the single-cut correlator of the active window with $\Delta S_{L\cup R}=\mathcal G(1)+o(1)$ and $\Delta I=o(1)$. Inside the overlap $\max(a_L,a_R)<t<\min(b_L,b_R)$, the two twist operators $z_1^R$ and $\bar z_1^L$ that have crossed the join fuse to the identity at $-1$, while the remaining six fuse to the identity at $+1$; by $\mathbb Z_2$ symmetry the BCC correlator then reduces to the $(+,+)$ reference, giving $\Delta S_{L\cup R}=o(1)$ and
\begin{equation}
\begin{aligned}
 \Delta I_{\mathrm{Ising}}
 &=2\mathcal G(1)\,\mathbf 1_{\max(a_L,a_R)<t<\min(b_L,b_R)}+o(1)\\
 &=2(\gamma_{\rm E}+\log 2-1)\,
 \mathbf 1_{\max(a_L,a_R)<t<\min(b_L,b_R)}+o(1).
\end{aligned}
 \label{eq:wedge-ising-bcc-mi}
\end{equation}
For $a_L<a_R<b_L<b_R$, at the overlap entry front $t=a_R+\epsilon s$, $\bar z_1^L$ sits at $-1$, $z_1^R$ remains at $e^{2\ii\vartheta}$, and the remaining six twist operators fuse to the identity at $+1$. This leaves a single branch cut between $-1$ and $e^{2\ii\vartheta}$ of complementary half-chord $\frac12|e^{2\ii\vartheta}+1|=\sqrt{1-y^2}$, so $\Delta S_{L\cup R}=\mathcal G(\sqrt{1-y^2})+o(1)$ and
\begin{equation}
 \Delta I_{\mathrm{Ising}}^{\rm front}
 =\mathcal G(1)+\mathcal G(y)-\mathcal G(\sqrt{1-y^2}).
\end{equation}
The overlap exit front at $t=b_L+\epsilon s$ obeys the same formula with $y=y_{\rm out}$, while the outer fronts at $t=a_L,b_R$ give $\Delta I^{\rm front}=o(1)$. This matches the ballistic front geometry of Fig.~\ref{fig:ising-mi-quasiparticle}, where $L$ and $R$ capture complementary portions of the left- and right-moving fronts, even though the reversed R\'enyi hierarchy \eqref{eq:rever} already rules out an independent tensor-product pair. Both the plateau and the separated-front profile agree with the Majorana lattice results in Fig.~\ref{fig:ising-mi-comparison}(a,c) ($n=1$) and the exact finite-$\epsilon$ spin-CFT second-R\'enyi excess $\Delta I_2$ \cite{Calabrese:2010he,Fagotti:2010yr,Coser:2015dvp} (see Appendix~\ref{app:ising-renyi2}).

For symmetric mirror intervals with $a_L=a_R=a$, the overlap plateau is unchanged (Fig.~\ref{fig:ising-mi-comparison}(b)), but at the coincident entry front $t=a+\epsilon s$ four surviving twist operators sit at $\{+1,-1,e^{2\ii\vartheta},-e^{2\ii\vartheta}\}$ and no longer reduce to a single branch cut. At $n=2$, the resulting two-cut limit develops a shallow negative dip near $s=0$ followed by a slow $(1-p)^{1/8}$ rise (Fig.~\ref{fig:ising-mi-comparison}(d)), with an incoming tail $\Delta I_{2,\rm mirror}^{\rm in}\sim -\frac{1}{32}p^2$ as $p=y^2\to 0$. By contrast, the $n\to 1$ incoming tail is positive and steeper, $\Delta I_{1,\rm mirror}^{\rm in}\sim \frac{8}{45}p^4$, with no negative dip observed in the $n=1$ lattice data of Fig.~\ref{fig:ising-mi-comparison}(b). The derivations of both $\Delta I_{2,\rm mirror}^{\rm in}$ and $\Delta I_{1,\rm mirror}^{\rm in}$ are collected in Appendix~\ref{app:ising-renyi2}.

\begin{figure}[!htbp]
  \centering
  \includegraphics[width=\linewidth]{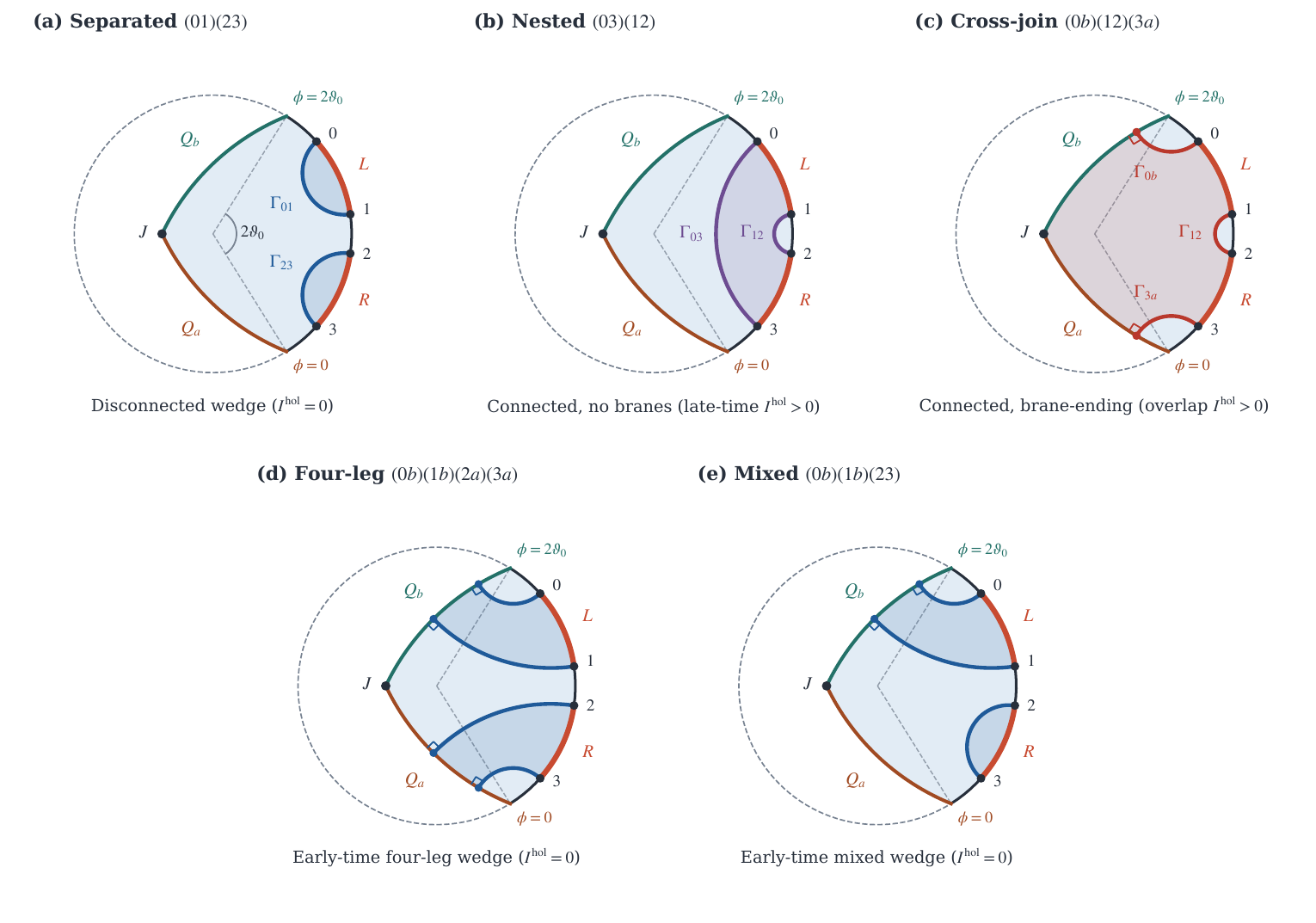}
  \caption{Representative HRT saddle topologies for $L=[-b_L,-a_L]$ and $R=[a_R,b_R]$ with endpoints $(0,1,2,3)=(-b_L,-a_L,a_R,b_R)$ in the global $\mathrm{AdS}_3$ strip wedge ($2\vartheta_0=\pi\alpha$). (a) Separated bulk pairing $(01)(23)$ ($I^{\rm hol}=0$). (b) Nested bulk pairing $(03)(12)$ ($I^{\rm hol}>0$). (c) Cross-join overlap saddle $(0b)(12)(3a)$, whose entanglement wedge contains the junction $J$. (d) Four-leg $(0b)(1b)(2a)(3a)$ and (e) mixed $(0b)(1b)(23)$ brane-separated saddles ($I^{\rm hol}=0$), illustrating the relevant topologies rather than every brane labeling.}
  \label{fig:holo-bcc-mi-rt}
\end{figure}

\paragraph{Holographic mutual information.}
In the global $\mathrm{AdS}_3$ strip wedge of opening $2\vartheta_0=\pi\alpha$, $S_{L\cup R}$ minimizes over all admissible multi-geodesic topologies of the four ordered endpoints $(0,1,2,3)\equiv(-b_L,-a_L,a_R,b_R)$ (Fig.~\ref{fig:holo-bcc-mi-rt}). The bulk-only candidates are the separated pairing $(01)(23)$ with $I^{\rm hol}=0$ (Fig.~\ref{fig:holo-bcc-mi-rt}(a)) and the nested pairing $(03)(12)$ with $I^{\rm hol}>0$ (Fig.~\ref{fig:holo-bcc-mi-rt}(b)). Including brane-ending legs adds brane-separated saddles that can dominate at early times even at equal tension (Fig.~\ref{fig:holo-bcc-mi-rt}(d,e)), together with cross-join saddles $(0i)(12)(3j)$ with $i,j\in\{a,b\}$.

In the narrow-slit limit inside the overlap $\max(a_L,a_R)<t<\min(b_L,b_R)$, the outer endpoints $0$ and $3$ approach $Q_b$ and $Q_a$ to within $O(\epsilon)$ while $1$ and $2$ sit near the midpoint $\vartheta_0$. Both bulk-only pairings then scale as $O(\epsilon^2)$, whereas the cross-join saddle $(0b)(12)(3a)$ (Fig.~\ref{fig:holo-bcc-mi-rt}(c)) scales as $O(\epsilon^4)$ and dominates, as shown in Eq.~\eqref{eq:wedge-holo-bcc-mi} of Appendix~\ref{app:holo-bcc-geometry}, yielding the equal-tension plateau excess $\Delta I^{\rm hol}=2\mathcal{B}_\alpha(\pi/2)+o(c)$. At an isolated overlap front, with $q=\pi/4+\tfrac12\arctan s$ at $a_R$ or $q=\pi/4-\tfrac12\arctan s$ at $b_L$ as in Sec.~\ref{sec:wedge-single-interval}, the three entropy excesses are $\mathcal{B}_\alpha(\pi/2)$, $\mathcal{B}_\alpha(q)$, and $\mathcal{B}_\alpha(\pi/2-q)$, giving
\begin{equation}
 \Delta I_{\rm front}^{\rm hol}=\mathcal{B}_\alpha(\pi/2)+\mathcal{B}_\alpha(q)-\mathcal{B}_\alpha(\pi/2-q)
 =\frac{c}{6}\log\!\left[
 \frac{\sin(\pi\alpha/2)}{\alpha}
 \frac{\sin(\alpha q)\cos q}{\sin[\alpha(\pi/2-q)]\sin q}\right].
\end{equation}

In contrast to the Ising two-cut correlator, a coincident mirror entry front with $a_L=a_R=a$ and $t=a+\epsilon s$ remains closed-form in the holographic saddle: whenever $(0b)(12)(3a)$ dominates, both null half-separations of $(12)$ approach $\pi/2-q$, giving $\Delta S_{L\cup R}^{\rm hol}=2\mathcal{B}_\alpha(\pi/2-q)$ and $\Delta I_{\rm mirror}^{\rm hol}=2[\mathcal{B}_\alpha(q)-\mathcal{B}_\alpha(\pi/2-q)]$. At late times $t>\max(b_L,b_R)$, all four endpoints cluster near the midpoint far from both branes, so brane-ending saddles drop out and the competition between $(01)(23)$ and $(03)(12)$ recovers the full-line vacuum mutual information $\max\!\big(0,\frac{c}{3}\log\frac{\chi_{\rm cr}}{1-\chi_{\rm cr}}\big)$ with $\chi_{\rm cr}=(b_L-a_L)(b_R-a_R)/[(b_L+a_R)(b_R+a_L)]$.

\begin{figure}[!htbp]
  \centering
  \begin{subfigure}[b]{0.48\linewidth}
    \centering
    \includegraphics[width=\linewidth]{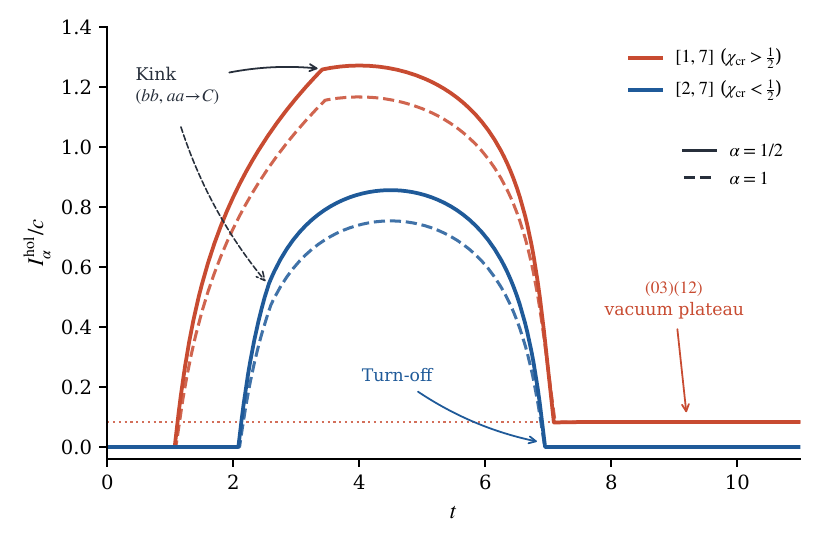}
    \caption{}
    \label{fig:holo-bcc-mi-transitions}
  \end{subfigure}\hfill
  \begin{subfigure}[b]{0.48\linewidth}
    \centering
    \includegraphics[width=\linewidth]{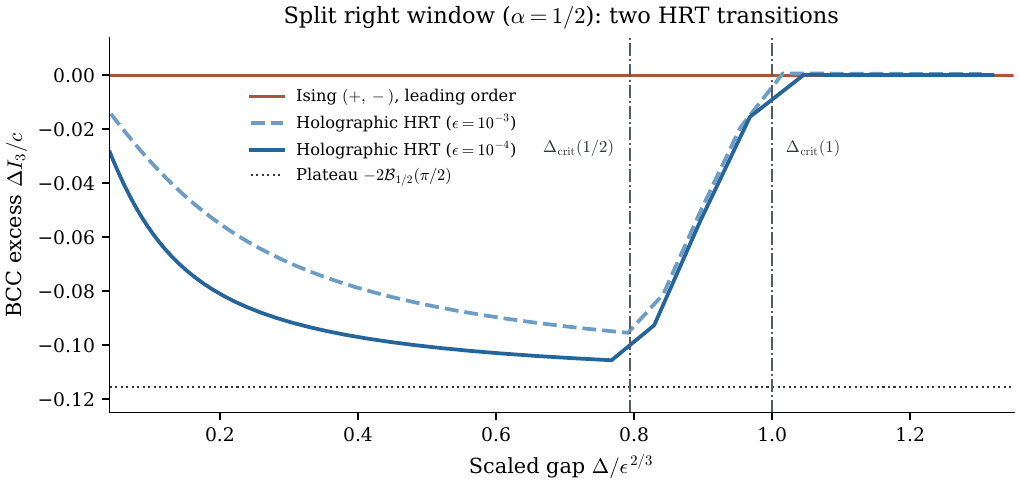}
    \caption{}
    \label{fig:wedge-bcc-i3-comparison}
  \end{subfigure}
  \caption{Sharp large-$c$ HRT transitions in holographic mutual and tripartite information. (a) Equal-tension mutual information $I_\alpha^{\rm hol}/c$ at $\epsilon=0.2$ and $\eta=-0.54$ for mirror intervals $[1,7]$ ($\chi_{\rm cr}=9/16>1/2$) and $[2,7]$ ($\chi_{\rm cr}=25/81<1/2$), comparing $\alpha=1/2$ (solid) and $\alpha=1$ (dashed), showing an abrupt turn-on into $(0b)(12)(3a)$, the single-interval $bb,aa\to C$ kink, and the late-time transition onto $\frac13\log(9/7)$ or $0$. (b) Split-receiver tripartite-information excess $\Delta I_3/c$ versus scaled gap $\Delta/\epsilon^{2/3}$ for $L=[-7,-1]$, $a=2$, $x_{\rm mid}=4$, $b=6$, at $\alpha=1/2$, $\eta=0$, and $\epsilon=10^{-3},10^{-4}$: the leading Ising $(+,-)$ excess vanishes, while the holographic curve approaches $-2\mathcal B_{1/2}(\pi/2)/c$ (dotted) before two $S(R_1\cup R_2)$ transitions at $\Delta_{\rm crit}(1/2)$ and $\Delta_{\rm crit}(1)$ (vertical dash-dotted lines, ratio $2^{-1/3}$ from \eqref{eq:gap-critical-prefactor}) return it to zero.}
  \label{fig:holo-bcc-mi-i3-transitions}
\end{figure}

At large $c$, the holographic mutual information exhibits sharp HRT phase transitions~\cite{Ebner:2026dpt} (Fig.~\ref{fig:holo-bcc-mi-transitions}), including the initial turn-on, the single-interval $bb,aa\to C$ kink, and the late-time $\chi_{\rm cr}=1/2$ threshold. Despite these large-$c$ transitions, in both the Ising and holographic models the leading BCC excess $\Delta I$ is confined to the overlap window, reflecting the cross-join saddle $(0b)(12)(3a)$ in $\mathrm{AdS}_3/\mathrm{BCFT}_2$ and chiral twist cancellation in the Ising CFT.

In the Ising $(+,-)$ join, the reversed excess R\'enyi ordering \eqref{eq:rever} already rules out an independent tensor-factor ansatz $\rho_{LR}^{ab}=\rho_{LR}^{aa}\otimes\sigma_{LR}$. In holographic CFTs, previous local-quench calculations exhibit a breakdown of the independent quasiparticle-pair picture~\cite{Kusuki:2019lcb,Kudler-Flam:2020url,Kudler-Flam:2020xwh}. We test the Araki--Lieb (AL) inequality $|S_L-S_R|\leq S_{L\cup R}$, equivalently $I(L:R)\leq 2\min(S_L,S_R)$, which holds for every physical state and whose saturation underlies holographic entanglement plateaux~\cite{Hubeny:2013plateaux}. Under an independent tensor factor with consistent reductions on $L$ and $R$, additivity gives $\Delta S_j=S(\sigma_j)$ and $\Delta I=I_\sigma(L:R)$, leading to the necessary condition
\begin{equation}
 \mathcal V_{\rm AL}\equiv\Delta I-2\min(\Delta S_L,\Delta S_R)\leq0.
\end{equation}
A positive value rules out the independent factor, whereas a nonpositive value leaves the test inconclusive. At a separated entry front, strict convexity of $\mathcal B_\alpha(q)$ gives $\mathcal V_{\rm AL}^{\rm hol}>0$ for $0<\alpha<1$. In the Ising $(+,-)$ join, strict concavity of $\mathcal G(\sqrt u)$ gives $\mathcal V_{\rm AL}^{\rm Ising}<0$. The R\'enyi criterion therefore excludes the independent factor even though the Araki--Lieb criterion is inconclusive.

We next split $R$ into two intervals $R_1$ and $R_2$ separated by a gap $\Delta$ and evaluate the tripartite information $I_3(L:R_1:R_2)$~\cite{Hayden:2011ag,Wall:2012uf,Bastianello:2020fyc,Caceffo:2023ntm} when the right-moving front reaches the center of the gap. For $\Delta\gg\epsilon$, the leading Ising $(+,-)$ excess vanishes. In the holographic model, the BCC insertion shifts the transition of $S(R_1\cup R_2)$ from $\Delta_{\rm crit}(1)$ to a smaller gap $\Delta_{\rm crit}(\alpha)=C(\alpha)\epsilon^{2/3}$ (Fig.~\ref{fig:wedge-bcc-i3-comparison}).

For $\epsilon\ll\Delta\ll\Delta_{\rm crit}(\alpha)$, the nested saddle dominates in both states, giving $\Delta I_3^{\rm hol}\equiv I_{3,\alpha}^{\rm hol}-I_{3,1}^{\rm hol}\to-2\mathcal B_\alpha(\pi/2)$. Between the two critical gaps, only the homogeneous state retains the nested saddle and the excess rises from its plateau. Above $\Delta_{\rm crit}(1)$, both saddles are disconnected and the excess vanishes.

For the original intervals $L$ and $R$, we also compute the holographic reflected entropy $S_R(L:R)=2E_W$ and the Markov gap $h_M(L:R)=S_R(L:R)-I^{\rm hol}(L:R)$~\cite{Takayanagi:2017knl,Dutta:2019gen,Kusuki:2019evw,Hayden:2021gno,Kusuki:2022bic}. At equal tension the leading BCC shifts in $S_R$ and $I^{\rm hol}$ cancel in the narrow-slit limit, so $\Delta h_M\to0$. At finite $\epsilon$, the insertion can move the connectivity threshold and produce a positive Markov gap. Appendices~\ref{app:holo-bcc-geometry} and~\ref{app:ewcs} give the details.

\section{Multi-sheet reconnection quench}
\label{sec:multi-sheet-proposal}
For the multi-sheet reconnection quench, we impose identical outer boundary conditions for simplicity. In the minimal two-sheet case $\nu=4$, the conformal map \eqref{eq:multi-sheet-map} specializes to
\begin{equation}
 \zeta(w)=\frac{w+\ii\epsilon}{w-\ii\epsilon}=(-\ii z)^4=z^4,\qquad w=\ii\epsilon\,\frac{\zeta+1}{\zeta-1},
\end{equation}
mapping the quadrants $0<\arg z<\pi/2$ (sheet~I) and $\pi/2<\arg z<\pi$ (sheet~II) onto the two slit $w$-sheets of Fig.~\ref{fig:two-sheet-n4}, with the pre-quench $BC$ junction along $\arg z=\pi/2$ and physical outer boundaries on $A$ ($\arg z=0$) and $D$ ($\arg z=\pi$). On the $t=0$ slice $|z|=1$, the spatial coordinate on each sheet is
\begin{equation}
 x=\epsilon\cot(2\arg z),
 \label{eq:multi-sheet-real-slice}
\end{equation}
decreasing monotonically from $+\infty$ to $-\infty$ across $A\to B$ on sheet~I and $C\to D$ on sheet~II. At $t=0$, the quench cuts the pre-quench $BC$ junction and reconnects the half-lines into two decoupled final sheets, $AB$ and $CD$. Although decoupled post-quench evolution preserves the full-sheet Schmidt spectrum across $AB\,|\,CD$ (including the total sheet entropy $S(AB)$), the cross-sheet mutual information $I(X:Y)=S(X)+S(Y)-S(X\cup Y)$ between finite spatial windows resolves how pre-quench correlations redistribute across the two sheets.

Spatial reflection $\arg z\mapsto\pi-\arg z$ swaps sheets~I and~II ($A\leftrightarrow D$, $B\leftrightarrow C$), enforcing $I_{BD}=I_{AC}$ and leaving three inequivalent cross-sheet channels: $AC$, $AD$, and $BC$.
\subsection{Free Dirac CFT}
\label{sec:multi-sheet-dirac-mi}
We compute $I(X:Y)$ for a free massless Dirac fermion CFT by mapping the two-sheet geometry onto the upper half-plane. Under Lorentzian continuation, a point $(x,t)$ on sheet $s\in\{\mathrm I,\mathrm{II}\}$ maps onto the unit circle at $z=e^{\ii\vartheta_s^+(x,t)}$ and $\bar z=e^{-\ii\vartheta_s^-(x,t)}$, with null angles
\begin{equation}
 \vartheta_{\rm I}^\pm(x,t)=\frac12\theta(x\mp t),\qquad
 \vartheta_{\rm II}^\pm(x,t)=\frac{\pi}{2}+\frac12\theta(x\mp t),
\end{equation}
where $\theta(x)=\frac{\pi}{2}-\arctan(x/\epsilon)$ is the same function as in \eqref{eq:ising-bcc-twist-points}. By the standard doubling trick on the upper half-plane, the reflecting boundary combines the holomorphic (right-moving, $x-t$) and antiholomorphic (left-moving, $x+t$) Dirac fermions into a single chiral fermion on the full complex plane. Each real-time interval $X=[x_1,x_2]_s$ therefore unfolds onto two angular arcs on the unit circle $|z|=1$: a right-moving arc $E_X^{\rm R}=(\vartheta_s^+(x_2),\vartheta_s^+(x_1))$ on the upper semicircle (the image of $z$ for $x\in[x_1,x_2]$) and a left-moving arc $E_X^{\rm L}=(-\vartheta_s^-(x_1),-\vartheta_s^-(x_2))$ on the lower semicircle (the image of $\bar z$). Writing the ordered arcs of two intervals $X$ and $Y$ as $E_X^p=(u_p,v_p)$ and $E_Y^q=(u'_q,v'_q)$ ($p,q\in\{\mathrm R,\mathrm L\}$), the Casini--Huerta formula~\cite{Casini:2009vk} yields
\begin{equation}
 I(X:Y)=\frac16\sum_{p,q=\mathrm R,\mathrm L}\log R_{pq},\qquad
 R_{pq}=\left|\frac{\sin[(u'_q-u_p)/2]\sin[(v'_q-v_p)/2]}
 {\sin[(u'_q-v_p)/2]\sin[(v'_q-u_p)/2]}\right|.
 \label{eq:g4-dirac-mi-crossratio}
\end{equation}

\paragraph{Cross-sheet channels.}
Consider one finite interval on each sheet, choosing $X_A=[a_1,b_1]_{\rm I}$ or $X_B=[-b_1,-a_1]_{\rm I}$ on sheet~I and $X_C=[a_2,b_2]_{\rm II}$ or $X_D=[-b_2,-a_2]_{\rm II}$ on sheet~II, with $0<a_j<b_j$. In the narrow-slit limit, inside the overlap window $\max(a_1,a_2)<t<\min(b_1,b_2)$ away from the fronts, $x-t$ changes sign across any $x>0$ interval $X$ while $x+t>0$, so its right-moving arc $E_X^{\rm R}$ spans a quadrant of width $\approx\pi/2$ while $E_X^{\rm L}$ shrinks to $O(\epsilon)$; conversely, across any $x<0$ interval $X$, $x+t$ changes sign while $x-t<0$, so $E_X^{\rm L}$ spans $\approx\pi/2$ while $E_X^{\rm R}$ shrinks to $O(\epsilon)$.

\begin{figure}[htbp]
 \centering
 \includegraphics[width=\linewidth]{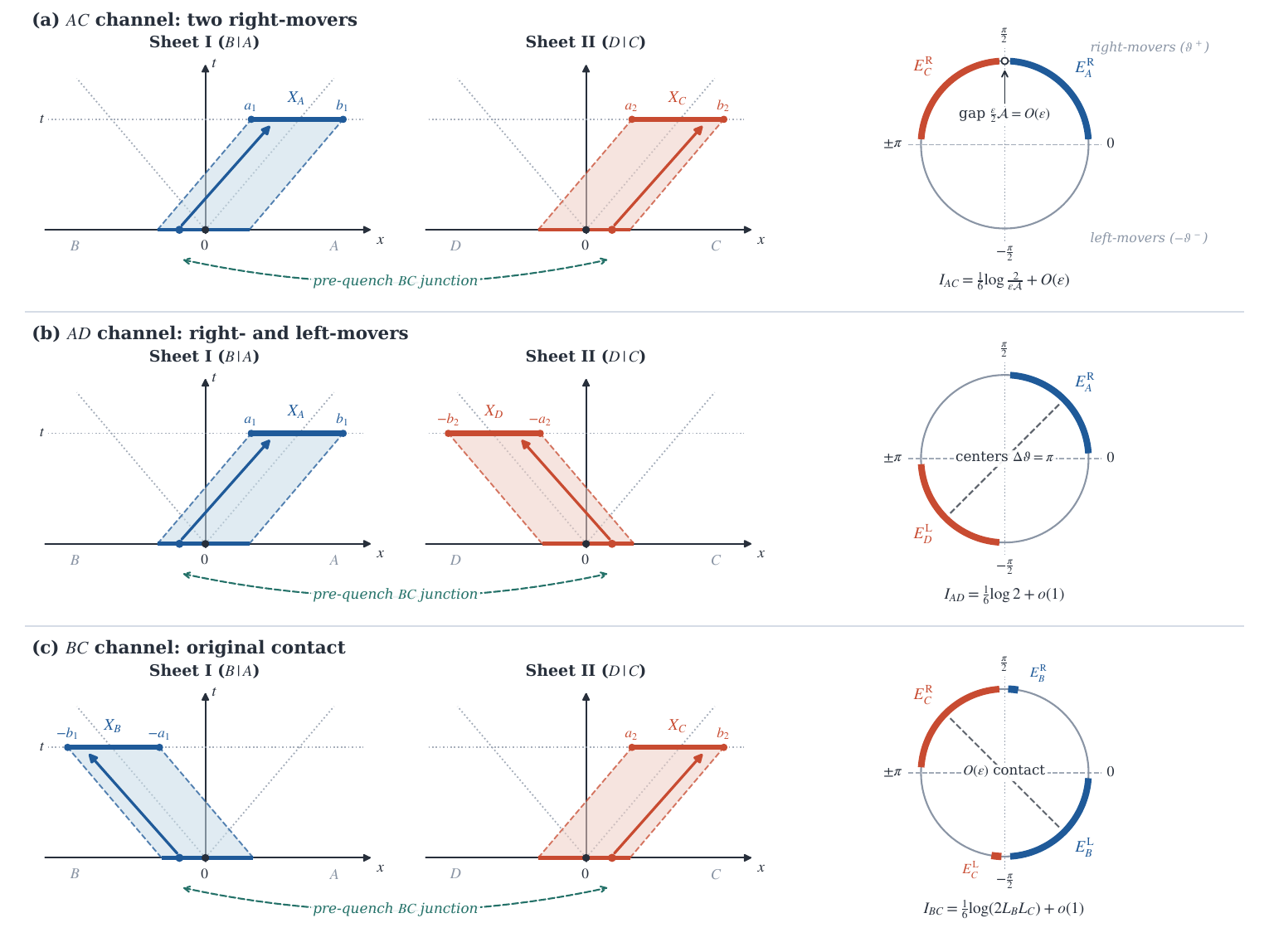}
 \caption{Ballistic propagation of chiral modes in the two-sheet Dirac quench during the overlap window for the three cross-sheet channels (a) $AC$, (b) $AD$, and (c) $BC$. Left: The characteristic lines on sheets~I and~II trace the modes in $X_A,X_B,X_C,X_D$ back to the pre-quench $BC$ junction. Right: The corresponding unfolded arcs on the unit circle. In $AC$, the two long arcs approach within $O(\epsilon)$ of each other. In $AD$, they are diametrically opposite. In $BC$, each long arc approaches the opposite short arc within $O(\epsilon)$.}
 \label{fig:g4-dirac-mi-rays}
\end{figure}

For the $AC$ channel, the two long right-moving arcs are $E_A^{\rm R}=(\vartheta_{\rm I}^+(b_1),\vartheta_{\rm I}^+(a_1))$ and $E_C^{\rm R}=(\vartheta_{\rm II}^+(b_2),\vartheta_{\rm II}^+(a_2))$. Inside the overlap (Fig.~\ref{fig:g4-dirac-mi-rays}(a)), $b_j>t>a_j$ places their endpoints at $\vartheta_{\rm I}^+(b_1)=O(\epsilon)$, $\vartheta_{\rm I}^+(a_1)=\frac{\pi}{2}-\frac12\arctan\frac{\epsilon}{t-a_1}$, $\vartheta_{\rm II}^+(b_2)=\frac{\pi}{2}+\frac12\arctan\frac{\epsilon}{b_2-t}$, and $\vartheta_{\rm II}^+(a_2)=\pi-O(\epsilon)$. The two junction-facing endpoints approach within $\vartheta_{\rm II}^+(b_2)-\vartheta_{\rm I}^+(a_1)=\frac{\epsilon}{2}\mathcal A+O(\epsilon^3)$, where $\mathcal A=(t-a_1)^{-1}+(b_2-t)^{-1}$, while the other three angular differences in \eqref{eq:g4-dirac-mi-crossratio} approach $\pi/2$, $\pi/2$, and $\pi$. Thus $R_{\rm RR}=2/(\epsilon\mathcal A)+O(1)$, and since the remaining pairings involve short $O(\epsilon)$ arcs and contribute $O(\epsilon)$ overall,
\begin{equation}
 I_{AC}=\frac16\log\frac{2}{\epsilon\mathcal A}+O(\epsilon).
 \label{eq:g4-dirac-mi-ac-overlap}
\end{equation}
This logarithmic enhancement reflects chiral vacuum correlations across the cut $BC$ junction transported along right-moving characteristics. For the $AD$ channel, the two long arcs $E_A^{\rm R}\to[0,\pi/2]$ and $E_D^{\rm L}\to[-\pi,-\pi/2]$ sit diametrically opposite on the unit circle (Fig.~\ref{fig:g4-dirac-mi-rays}(b)), so \eqref{eq:g4-dirac-mi-crossratio} yields the bounded plateau
\begin{equation}
 I_{AD}=\frac16\log 2+o(1).
\end{equation}

For the original contact $BC$, at $t<\min(a_1,a_2)$ before the fronts arrive, both same-chirality pairs of short arcs sit within $O(\epsilon)$ across $\arg z=\pi/2$, reproducing the vacuum value $I_{BC}=-\frac13\log(1-\chi_{\rm cr})+o(1)$ with
\begin{equation}
 \chi_{\rm cr}=\frac{(b_1-a_1)(b_2-a_2)}{(b_1+a_2)(b_2+a_1)}.
\end{equation}
Inside the overlap (Fig.~\ref{fig:g4-dirac-mi-rays}(c)), the long arcs $E_B^{\rm L}\to[-\pi/2,0]$ and $E_C^{\rm R}\to[\pi/2,\pi]$ contribute $\frac16\log 2$ to $I_{BC}$, while each long arc comes within $O(\epsilon)$ of the partner's short arc across the junction, contributing $\frac16\log L_B$ and $\frac16\log L_C$ with
\begin{equation}
 L_B=\frac{(b_2-t)^{-1}+(t+a_1)^{-1}}{(b_2-t)^{-1}+(t+b_1)^{-1}},\qquad
 L_C=\frac{(b_1-t)^{-1}+(t+a_2)^{-1}}{(b_1-t)^{-1}+(t+b_2)^{-1}},
\end{equation}
so $I_{BC}=\frac16\log(2L_BL_C)+o(1)$ varies smoothly across the overlap. For mirror windows with $a_j=a$ and $b_j=b$, one has $L_B(a^+)=L_C(a^+)=(1-\chi_{\rm cr})^{-1}$, so across the entry front at $t=a$ the narrow-slit value jumps upward by $\frac16\log 2$ as the two arcs $E_B^{\rm L}$ and $E_C^{\rm R}$ expand from $O(\epsilon)$ to length $\pi/2$, smoothed over width $O(\epsilon)$ at finite $\epsilon$. At late times $t\to\infty$ with fixed $\epsilon$, all four arcs shrink to width $\epsilon\Delta x/(2t^2)$ at fixed angular separations, giving the common algebraic tail
\begin{equation}
 I\sim\frac{\epsilon^2(b_1-a_1)(b_2-a_2)}{16t^4}
 \label{eq:g4-dirac-mi-late}
\end{equation}
for all three channels. The exact time evolution of $I(X:Y)$ across all three channels closely tracks these narrow-slit limits and is shown alongside the holographic results in Fig.~\ref{fig:g4-mi-comparison}(a).

Mutual information includes classical correlations. To probe quantum entanglement across the sheets, we also compute the fermionic logarithmic negativity. In the unfolded Neveu--Schwarz vacuum of the free massless Dirac fermion, every flux sector in both the R\'enyi entropy and the fermionic partial time reversal shares the same geometric cross-ratio factor $\sum_{p,q}\log R_{pq}$ from \eqref{eq:g4-dirac-mi-crossratio}~\cite{Casini:2009vk,Shapourian:2016cqu,Shapourian:2018lsz,Shapourian:2019xfi}. As a result, the fermionic logarithmic negativity is strictly proportional to the mutual information for all two-region configurations studied here, including the general even-$\nu$ geometry~\cite{Kudler-Flam:2020url},
\begin{equation}
 \mathcal E_f(X:Y)=\log\|\rho_{XY}^{R_Y}\|_1=\frac34 I(X:Y).
 \label{eq:multisheet-dirac-ptr-exact}
\end{equation}

\subsection{Holographic BCFT}
\label{sec:multi-sheet-holographic-mi}
We evaluate the same two-sheet channels at leading order in $c\gg 1$ in the dual holographic BCFT with a single uniform-tension EOW brane \cite{Takayanagi:2011zk}. As in Sec.~\ref{sec:wedge-proposal}, denote the tension parameter by $\eta=\operatorname{arctanh}\mathcal T=6\log g/c$ with $|\mathcal T|<1$.

Following the embedding-space prescription of Sec.~\ref{sec:wedge-single-interval}, we compute $I^{\rm hol}(X:Y)$ in global $\mathrm{AdS}_3$ by ordering the four physical endpoints of $X$ and $Y$ in increasing null angles $\vartheta_1^\pm<\vartheta_2^\pm<\vartheta_3^\pm<\vartheta_4^\pm$. Up to common UV cutoffs, conformal Jacobians, and an overall constant per endpoint, a direct geodesic joining endpoints $i,j$ contributes $\frac{c}{6}\log G_{ij}$ to the entropy and an orthogonal brane leg at endpoint $i$ contributes $\frac{c}{6}\log(W_i e^{\eta})$, where
\begin{equation}
 G_{ij}=\sin\frac{\vartheta_j^+-\vartheta_i^+}{2}
        \sin\frac{\vartheta_j^--\vartheta_i^-}{2},
 \qquad W_i=\sin\frac{\vartheta_i^++\vartheta_i^-}{2}.
\end{equation}
There are three competing candidate topologies for $S(X\cup Y)$: the separated saddle ${\cal W}_{\rm sep}$, the nested pairing ${\cal W}_{\rm nest}$, and the mixed brane-ending saddle ${\cal W}_{\rm mix}$, with exponential length factors
\begin{align}
 {\cal W}_{\rm sep}&=\min(G_{12},W_1W_2e^{2\eta})
                    \min(G_{34},W_3W_4e^{2\eta}),\\
 {\cal W}_{\rm nest}&=G_{14}G_{23},\qquad
 {\cal W}_{\rm mix}=G_{23}W_1W_4e^{2\eta}.
\end{align}
The holographic mutual information is $I^{\rm hol}(X:Y)=\frac{c}{6}\log({\cal W}_{\rm sep}/\min{\cal W})$, minimizing over ${\cal W}_{\rm sep}$, ${\cal W}_{\rm nest}$, and ${\cal W}_{\rm mix}$. In the single-brane geometry, every minimal configuration automatically stays inside the physical bulk and admits a common achronal relative homology slice \cite{Hubeny:2007xt}.

\begin{figure}[htbp]
 \centering
 \includegraphics[width=\linewidth]{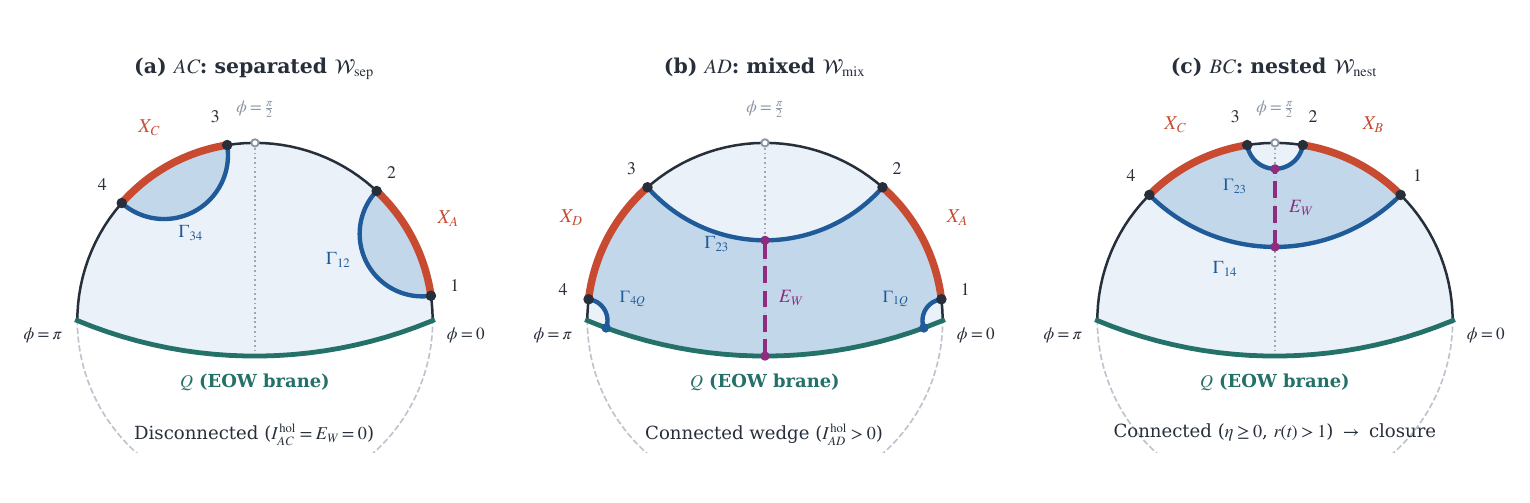}
 \caption{Spatial projection of the competing HRT saddles (blue) and entanglement-wedge cross-sections $E_W$ (purple dashed) onto the global $\mathrm{AdS}_3$ half-disk $\phi\in[0,\pi]$ with a uniform-tension EOW brane $Q$ during the overlap window. (a) For $AC$, the separated saddle ${\cal W}_{\rm sep}$ always dominates. (b) In the connected phase of $AD$, the mixed saddle ${\cal W}_{\rm mix}$ dominates, with $E_W$ running orthogonally from $\Gamma_{23}$ to $Q$. (c) In the connected phase of $BC$, the nested saddle ${\cal W}_{\rm nest}$ dominates for $\eta\ge 0$, with $E_W$ bridging $\Gamma_{23}$ and $\Gamma_{14}$. In the same phase, the mixed saddle ${\cal W}_{\rm mix}$ dominates for $\eta<0$, and $E_W$ terminates on an outer brane leg (Appendix~\ref{app:ewcs}).}
 \label{fig:g4-holo-mi-saddles}
\end{figure}

To visualize the competing saddles on the global semicircle $\phi\in[0,\pi]$, we project each point $(x,t)$ onto its spatial angle $\phi_s(x,t)=\frac12[\vartheta_s^+(x,t)+\vartheta_s^-(x,t)]$. In the narrow-slit limit $\epsilon\to 0$ at $t>0$, the sheet-I angles approach
\begin{equation}
\big(\vartheta_{\rm I}^+,\,\vartheta_{\rm I}^-\big)\longrightarrow
\begin{cases}
 (0,\,0), & x>t,\\
 (\frac{\pi}{2},\,0), & |x|<t,\\
 (\frac{\pi}{2},\,\frac{\pi}{2}), & x<-t,
\end{cases}
\qquad
\phi_{\rm I}(x,t)\longrightarrow
\begin{cases}
 0, & x>t,\\
 \frac{\pi}{4}, & |x|<t,\\
 \frac{\pi}{2}, & x<-t,
\end{cases}
\end{equation}
up to $O(\epsilon)$ corrections, and $\phi_{\rm II}=\phi_{\rm I}+\frac{\pi}{2}$. Inside the overlap window $\max(a_1,a_2)<t<\min(b_1,b_2)$, the four windows therefore map to the four fixed quarters $X_A\to(0^+,\frac{\pi}{4})$, $X_B\to(\frac{\pi}{4},\frac{\pi}{2}^-)$, $X_C\to(\frac{\pi}{2}^+,\frac{3\pi}{4})$, and $X_D\to(\frac{3\pi}{4},\pi^-)$, as shown in Fig.~\ref{fig:g4-holo-mi-saddles}.

\paragraph{Cross-sheet channels.}
For each cross-sheet channel, $I^{\rm hol}>0$ is possible only when the separated saddle ${\cal W}_{\rm sep}$ fails to dominate (Fig.~\ref{fig:g4-holo-mi-saddles}).

For the $AC$ channel, the separated saddle always dominates, so $I_{AC}^{\rm hol}=0$. By monotonicity of mutual information, $I_{AC}^{\rm hol}$ is bounded above by the half-line limit $[0,b_1]_{\rm I}$ and $[0,b_2]_{\rm II}$ as $b_1,b_2\to\infty$. Defining $\vartheta_0^\pm\equiv\vartheta_{\rm I}^\pm(0,t)=\frac12\theta(\mp t)\in(0,\frac{\pi}{2})$, which satisfy $\vartheta_0^++\vartheta_0^-=\frac{\pi}{2}$, the four ordered endpoints approach $\vartheta_1^\pm\to 0^+$, $\vartheta_2^\pm=\vartheta_0^\pm$, $\vartheta_3^\pm\to\frac{\pi}{2}^+$, and $\vartheta_4^\pm=\frac{\pi}{2}+\vartheta_0^\pm$. This gives $G_{12},G_{23},G_{34}\to\sin\frac{\vartheta_0^+}{2}\sin\frac{\vartheta_0^-}{2}$, $G_{14}\to\cos\frac{\vartheta_0^+}{2}\cos\frac{\vartheta_0^-}{2}$, and $W_2=W_4=\sin\frac{\pi}{4}$. Since ${\cal W}_{\rm sep}\le G_{12}G_{34}$ and ${\cal W}_{\rm sep}\le (W_1W_2e^{2\eta})G_{34}$, comparing ${\cal W}_{\rm nest}$ and ${\cal W}_{\rm mix}$ against these two separated branches cancels both $W_1$ and the tension factor $e^{2\eta}$, yielding
\begin{equation}
 \frac{{\cal W}_{\rm nest}}{G_{12}G_{34}}=\frac{G_{14}G_{23}}{G_{12}G_{34}}\longrightarrow\cot\frac{\vartheta_0^+}{2}\cot\frac{\vartheta_0^-}{2}>1,
 \qquad
 \frac{{\cal W}_{\rm mix}}{(W_1W_2e^{2\eta})G_{34}}=\frac{G_{23}W_4}{G_{34}W_2}\longrightarrow 1.
\end{equation}
Hence ${\cal W}_{\rm sep}$ always dominates\footnote{At finite $b_1,b_2$, one still has $W_2=W_4=\sin(\pi/4)$ while $G_{23}>G_{34}$, so the second ratio stays strictly above $1$ rather than approaching $1$ from below.} and $I^{\rm hol}([0,b_1]_{\rm I}:[0,b_2]_{\rm II})=0$. By monotonicity and spatial reflection, $I_{AC}^{\rm hol}=I_{BD}^{\rm hol}=0$ identically for all finite windows and all $|\mathcal T|<1$ (Fig.~\ref{fig:g4-holo-mi-saddles}(a)). The channel that is logarithmically enhanced in the free Dirac CFT thus vanishes at $O(c)$.

For the $BC$ channel, take mirror windows $X_B=[-b,-a]_{\rm I}$ and $X_C=[a,b]_{\rm II}$ and define $r(t)=\frac{(b-a)(b-t)}{2b(t+a)}$, which decreases monotonically from $(b-a)^2/(4ab)$ at $t=a^+$. At $t<a$ before front arrival, all four endpoints cluster near $\phi=\frac{\pi}{2}$, where ${\cal W}_{\rm sep}$ and ${\cal W}_{\rm nest}$ scale as $O(\epsilon^4)$ while ${\cal W}_{\rm mix}=O(\epsilon^2)$, recovering the vacuum value $I_{BC}^{\rm hol}/c=\frac13\max\!\big(0,\log\frac{\chi_{\rm cr}}{1-\chi_{\rm cr}}\big)+o(1)$. Inside the overlap $a<t<b$, the quarter-arc geometry places the outer endpoints near $\phi=\frac{\pi}{4},\frac{3\pi}{4}$ with $G_{14}=W_1W_4\to\frac12$ and the inner endpoints within $O(\epsilon)$ of $\phi=\frac{\pi}{2}$ with $W_2=W_3\to 1$, while $G_{12}=G_{34}\simeq\frac{1}{\sqrt2}r(t)\sqrt{G_{23}}$ and $G_{23}\simeq[\epsilon b/(2(b^2-t^2))]^2$. The three candidates therefore reduce to
\begin{equation}
 {\cal W}_{\rm sep}\simeq\frac12 r(t)^2 G_{23},\qquad
 {\cal W}_{\rm nest}\simeq\frac12 G_{23},\qquad
 {\cal W}_{\rm mix}\simeq\frac12 e^{2\eta} G_{23},
\end{equation}
yielding
\begin{equation}
 \frac{I_{BC}^{\rm hol}}{c}
 =
 \begin{cases}
  \frac13\log r(t)+o(1), & \eta\ge 0,\; r(t)>1,\\
  \frac13\big(\log r(t)+|\eta|\big)+o(1), & \eta<0,\; r(t)>e^{\eta},\\
  0, & \text{otherwise}.
 \end{cases}
 \label{eq:g4-holo-mi-bc-mirror}
\end{equation}
The connected wedge is realized by ${\cal W}_{\rm nest}$ for $\eta\ge 0$ (Fig.~\ref{fig:g4-holo-mi-saddles}(c)) and by ${\cal W}_{\rm mix}$ for $\eta<0$. At the disconnection transition, the mutual information reaches zero with a kink, for example at $t=70/29$ when $(a,b)=(1,10)$ and $\eta=0$. The Dirac mutual information instead decays smoothly as $t^{-4}$.

For the $AD$ channel, take mirror windows $X_A=[a,b]_{\rm I}$ and $X_D=[-b,-a]_{\rm II}$ inside the overlap $a<t<b$. Now the inner endpoints sit near $\phi=\frac{\pi}{4},\frac{3\pi}{4}$ with $W_2=W_3\to\frac{1}{\sqrt2}$ and $G_{23}\to\frac12$, while the outer endpoints lie within $O(\epsilon)$ of the brane with $W_1=W_4\simeq\epsilon b/[2(b^2-t^2)]$, together with $G_{12}=G_{34}\simeq\frac{1}{\sqrt2}r(t)W_1$ and $G_{14}\to 1$. Hence ${\cal W}_{\rm nest}\to\frac12$ is subdominant to the $O(\epsilon^2)$ candidates
\begin{equation}
 {\cal W}_{\rm sep}\simeq\frac12 W_1^2\big[\min(r(t),e^{2\eta})\big]^2,\qquad
 {\cal W}_{\rm mix}\simeq\frac12 W_1^2 e^{2\eta},
\end{equation}
so ${\cal W}_{\rm mix}$ dominates for $0<\eta<\log r(t)$ (Fig.~\ref{fig:g4-holo-mi-saddles}(b)), giving
\begin{equation}
 \frac{I_{AD}^{\rm hol}}{c}
 =
 \begin{cases}
  \frac13\eta+o(1), & 0<\eta\le\frac12\log r(t),\\
  \frac13\big(\log r(t)-\eta\big)+o(1), & \frac12\log r(t)<\eta<\log r(t),\\
  0, & \text{otherwise}.
 \end{cases}
 \label{eq:g4-holo-mi-ad-mirror}
\end{equation}
A positive narrow-slit mutual information $I_{AD}^{\rm hol}>0$ exists for some tension if and only if $r(a^+)>1$, or equivalently $\chi_{\rm cr}>1/2$ and $b/a>3+2\sqrt2$. Define $t(y)$ by $\log r(t(y))=y$. For $0<2\eta<\log r(a^+)$, $I_{AD}^{\rm hol}$ stays at $c\eta/3$ until $t(2\eta)$ and then falls linearly in $\log r(t)$ to zero at $t(\eta)$. For $\eta<\log r(a^+)\le 2\eta$ with $\eta>0$, only the falling branch occurs. Comparing \eqref{eq:g4-holo-mi-bc-mirror} and \eqref{eq:g4-holo-mi-ad-mirror} at equal $\eta>0$ further shows that the $AD$ entanglement wedge always becomes disconnected before that of $BC$, $t_{\rm off}^{AD}=t(\eta)<t(0)=t_{\rm off}^{BC}$, with $I_{AD}^{\rm hol}\le\frac12 I_{BC}^{\rm hol}$ throughout their shared connected window.

\begin{figure}[htbp]
 \centering
 \includegraphics[width=\linewidth]{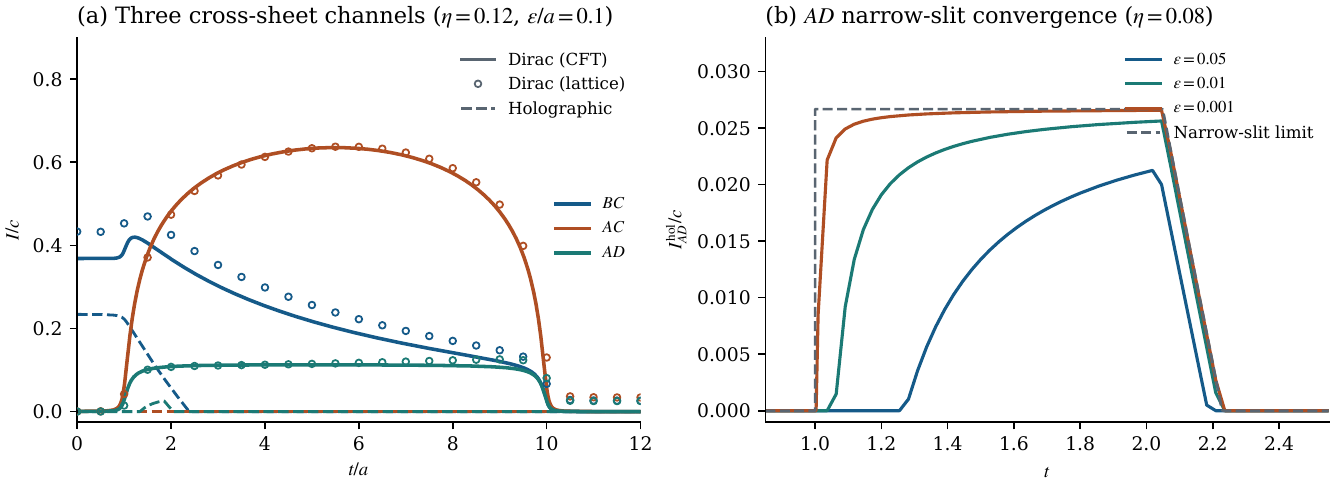}
 \caption{Cross-sheet mutual information for mirror distances
 $(a,b)=(1,10)$. (a) Dirac and holographic curves for all three channels at $\epsilon=0.1$ ($\epsilon/a=0.1$) with $\eta=0.12$ in the holographic theory, showing $I_{AC}^{\rm hol}=0$ and the disconnection order $t_{\rm off}^{AD}<t_{\rm off}^{BC}$.
 (b) Narrow-slit convergence of $I_{AD}^{\rm hol}/c$ at $\eta=0.08$.}
 \label{fig:g4-mi-comparison}
\end{figure}

Figure~\ref{fig:g4-mi-comparison} compares the three channels. In the free Dirac theory, $I_{AC}$ grows logarithmically as the slit narrows, whereas $I_{AD}$ approaches $\frac16\log 2$. In the bulk, $B$ separates $A$ from $C$ and $D$ separates $C$ from the outer brane boundary. Neither connected saddle can dominate for $AC$. Both $A$ and $D$ border $Q$, so the mixed saddle can connect them when $0<\eta<\log r(t)$.

\paragraph{Mutual information between unions of intervals.}
For mirror windows in the narrow-slit limit, once the $BC$ wedge disconnects, all four pairwise cross-sheet mutual informations vanish at order $c$. The total entanglement between the two sheets, however, remains conserved. Do correlations persist between the two unions of intervals at this order? We subtract the sum of the four pairwise mutual informations from the joint mutual information,
\begin{equation}
 \Delta I_{\rm joint}\equiv I(X_A\cup X_B:X_C\cup X_D)-\sum_{i\in\{A,B\},\,j\in\{C,D\}}I(X_i:X_j)
 \label{eq:four-window-joint-mi-def}
\end{equation}
for mirror windows $[a,b]$ on all four arms. In the free Dirac CFT, the Casini--Huerta formula \eqref{eq:g4-dirac-mi-crossratio} is strictly additive over disjoint arc pairs, giving the exact baseline $\Delta I_{\rm joint}^{\rm Dirac}=0$. In the uniform-tension holographic BCFT, inside the overlap $a<t<b$ the eight ordered endpoints $(0,1,\dots,7)$ place $0$ near $\phi=0$, $(1,2)$ across $\phi=\pi/4$, $(3,4)$ within $O(\epsilon)$ across the cut junction $\phi=\pi/2$, $(5,6)$ across $\phi=3\pi/4$, and $7$ near $\phi=\pi$. The sheet subregions $X_A\cup X_B$ and $X_C\cup X_D$ select $(0Q)(12)(3Q)$ and $(4Q)(56)(7Q)$, while the four-window union selects the admissible, pairwise-achronal cross-sheet saddle $(0Q)(12)(34)(56)(7Q)$, whose bridge $\Gamma_{34}$ has $W_3,W_4\to 1$ and $G_{34}\simeq[\epsilon b/(2(b^2-t^2))]^2$. Canceling common legs yields
\begin{equation}
 \frac{I^{\rm hol}(X_A\cup X_B:X_C\cup X_D)}{c}
 =\frac16\log\frac{W_3 W_4 e^{2\eta}}{G_{34}}
 =\frac13\log\!\left(\frac{2(b^2-t^2)}{\epsilon b}\right)+\frac13\eta+o(1),
 \label{eq:four-window-joint-mi-holo}
\end{equation}
At fixed $a<t<b$ and fixed $\eta$, the joint mutual information thus grows as $(c/3)\log(1/\epsilon)$. For example, at $(a,b)=(1,10)$, $\epsilon=10^{-5}$, $\eta=0$, and $t=4$, all four pairwise terms vanish at order $c$, yet $\Delta I_{\rm joint}^{\rm hol}/c=4.7781$. Related examples of connected wedges with disconnected subwedges occur in global holographic thermalization~\cite{Ju:2026hmd}. Here the bridge spans the cut junction.

\paragraph{Reflected entropy and the Markov gap.}
To characterize correlations in the connected entanglement wedges, we evaluate the holographic reflected entropy $S_R(X:Y)=2E_W$ and the Markov gap $h_M(X:Y)=S_R(X:Y)-I^{\rm hol}(X:Y)$~\cite{Takayanagi:2017knl,Dutta:2019gen,Kusuki:2019evw,Akers:2019gcv,Hayden:2021gno,Kusuki:2022bic}, where $E_W$ minimizes over admissible entanglement-wedge cross-sections. On the disconnected $AC$ and $BD$ wedges, $E_W=h_M=0$. On the connected $AD$ entanglement wedge ($a<t<b$, $0<\eta<\log r(t)$), the normal brane-ending cross-section from $\Gamma_{23}$ to $Q$ (Fig.~\ref{fig:g4-holo-mi-saddles}(b)) yields $S_R(A:D)/c=\frac13[\log(1+\sqrt2)+\eta]+o(1)$ and
\begin{equation}
 \frac{h_M(A:D)}{c}=
 \begin{cases}
  \frac13\log(1+\sqrt 2)+o(1), & 0<\eta\le\frac12\log r(t),\\
  \frac13\big[\log(1+\sqrt 2)+2\eta-\log r(t)\big]+o(1), & \frac12\log r(t)<\eta<\log r(t),
 \end{cases}
 \label{eq:g4-holo-ewcs-ad}
\end{equation}
so $\eta$ cancels identically on the mutual-information plateau, leaving a Markov gap that is independent of tension and time at leading order on the plateau and lies strictly above the corresponding single-endpoint value $\frac{c}{3}\log 2$ of Ref.~\cite{Hayden:2021gno}.

For the original contact $BC$ inside the overlap, the two connected branches have different narrow-slit limits for the Markov gap. At $\eta\ge 0$ with $r(t)>1$, the nested entanglement wedge gives a finite two-endpoint gap $h_M(B:C)/c=\frac23\log(1+\sqrt{1+1/r(t)})+O(\epsilon)>\frac23\log 2$. At fixed negative tension $\eta<0$ with $r(t)>e^{\eta}$, by contrast, the mixed wedge ${\cal W}_{\rm mix}$ dominates and its minimal cross-section terminates on an outer brane leg rather than on $Q$, yielding a logarithmically divergent Markov gap $h_M(B:C)/c=\frac16\log(1/\epsilon)+O(1)$ even though $I_{BC}^{\rm hol}/c=\frac13(\log r(t)+|\eta|)+o(1)$ remains bounded. The limits $\eta\to 0^-$ and $\epsilon\to 0$ therefore do not commute on the $BC$ wedge, with a finite-$\epsilon$ crossover controlled by the nested-to-mixed saddle switch. Appendix~\ref{app:ewcs} gives the derivation.

\subsection{Extensions to even \texorpdfstring{$\nu=2m$}{nu=2m} and distinct outer boundaries}
\label{sec:multi-sheet-extensions}
The two-sheet analysis extends directly to arbitrary even degree $\nu=2m\ge 4$ via \eqref{eq:multi-sheet-map}, which cuts $m-1$ initial junctions and reconnects $m$ decoupled final sheets while preserving the same qualitative contrast between free and holographic dynamics. We denote the $x>0$ and $x<0$ arms on sheet $s\in\{1,\dots,m\}$ by $A_s$ and $B_s$ (with $A_1$ and $B_m$ carrying the physical outer boundaries). In the free Dirac CFT, adjacent pairs of like sign $A_sA_{s+1}$ and $B_sB_{s+1}$ exhibit the logarithmic $\frac16\log(1/\epsilon)$ enhancement, while the other pairs remain bounded in the overlap. All channels decay as $t^{-4}$ at late times. In the uniform-tension holographic BCFT, the same geometric obstruction leaves $I^{\rm hol}=0$ at $O(c)$ for all same-sign pairs and all interior pairs $A_s B_{s'}$ ($s<s'$, $(s,s')\neq(1,m)$); besides the original contacts $B_s A_{s+1}$, only the exterior pair $A_1B_m$ borders the EOW brane $Q$ on both sides and can connect via ${\cal W}_{\rm mix}$ in a finite positive-tension window of $\eta$.

Imposing distinct boundary conditions on the two exterior boundaries $A_1$ and $B_m$ combines this reconnection geometry with the equal-tension intersecting-brane saddle of Sec.~\ref{sec:bcc-cusp} ($2\vartheta_0=\pi\alpha$), effectively rescaling the uniformized null angles to degree $\nu/\alpha$. In the narrow-slit limit for $\nu>4$, decreasing $\alpha$ narrows the positive-tension range of $\eta$ in which the exterior $A_1B_m$ entanglement wedge connects (generalizing the $AD$ window $0<\eta<\log r(t)$ of \eqref{eq:g4-holo-mi-ad-mirror}), while leaving it unchanged at leading order for $\nu=4$.

\section{Conclusion}
\label{sec:conclusion}
The energy pulses emitted by a joining quench do not uniquely determine how the half-lines were joined. At the same central charge and slit width, a change of boundary condition at a single join and a reconnection of several sheets can produce identical pulses on each half-line, as Eq.~\eqref{eq:joining-unified-stress} shows. Entanglement measurements probe two features of the preparation that the pulse alone leaves undetermined.

The first is how the boundary excitation modifies the entanglement generated at the join. In the Ising $(+,-)$ quench, the plateau excess obeys $\Delta S_A<\Delta S_{A,2}<\Delta S_{A,3}$. An independent tensor factor would contribute its own R\'enyi entropies, which cannot increase with the index. In the $(+,f)$ quench, the first three excesses have the usual ordering in the boundary OPE limit, and the asymmetry between the two banks disappears after the front exits. In the holographic model, the excesses at a separated front rule out an independent factor through the Araki--Lieb test. Varying the BCC weight at fixed equal tensions also shifts the critical gap $\Delta_{\rm crit}\propto\epsilon^{2/3}$ for a split interval.

The second is whether the mutual information between the two unions of intervals is exhausted by the four pairwise contributions. After reconnection, the two lines $AB$ and $CD$ evolve independently, so their Schmidt spectrum is fixed. In the free Dirac theory, the mutual information between the two unions of intervals is exactly the sum of the four pairwise terms. For mirror windows in the overlap, $I_{AC}$ and $I_{BD}$ each grow as $\frac16\log(1/\epsilon)$. The fermionic logarithmic negativity follows the same profile, $\mathcal E_f=\frac34 I$. In the uniform-tension holographic model, $I_{AC}$ vanishes at order $c$, while $I_{AD}$ can be nonzero in the narrow-slit limit only for $0<\eta<\log r(t)$. Even when all four pairwise terms vanish at this order, the joint mutual information grows as $(c/3)\log(1/\epsilon)$ at fixed time inside the overlap. The bulk geodesic spanning the cut junction enters the entropy of the four intervals together.

\section*{Acknowledgments}
This work was supported by a talent program of Shanxi Province and by Shanxi University.

\noindent\textbf{Statement of AI use.} We acknowledge the use of GPT Codex 6.2/6.3, Gemini4 Neon, and Kimi K3.1 Pro to help develop some of the ideas, carry out computations, and polish the writing. The authors conceived the study and take sole responsibility for the accuracy of this work.

\appendix

\section{Ising replica correlators and mirror-front tails}
\label{app:ising-renyi2}

In the doubled $z$-plane, let $m$ denote the number of physical endpoints of $X$, so that $m=2$ for a single interval $L$ or $R$ and $m=4$ for the two-interval union $L\cup R$. They produce $2m$ twist points on the unit circle, paired by reflection into $m$ mirror pairs $(z_k,\bar z_k)$. For the Ising spin CFT at $n=2$, the doubled replica surface has genus $m-1$, and the Neveu--Schwarz boundary condition selects $2^{m-1}$ even spin structures, indexed by unordered bipartitions $S\mid \bar S$ separating each mirror pair~\cite{Calabrese:2010he,Fagotti:2010yr,Coser:2015dvp}. Labeling the $2m$ twist points on $|z|=1$ by $z_i$ and introducing $d_{ij}=|z_i-z_j|$, we define
\begin{equation}
 \omega_S=\left(\prod_{i<j}d_{ij}\right)^{-1/16}\left(\prod_{i<j\in S}d_{ij}\prod_{i<j\in \bar S}d_{ij}\right)^{1/8},
 \qquad
 D_S=\sum_{i\in S}z_i-\sum_{i\in \bar S}z_i.
\end{equation}
The homogeneous $(+,+)$ and BCC $(+,-)$ second-R\'enyi correlators and their ratio are then
\begin{equation}
 \mathcal C_{2,++}(X)=2^{1-m}\sum_S \omega_S,
 \qquad
 R_2(X)\equiv\frac{\mathcal C_{2,+-}(X)}{\mathcal C_{2,++}(X)}=\frac{\sum_S \omega_S\big(1-|D_S|^2/16\big)}{\sum_S \omega_S}.
\end{equation}
In the bosonized two-copy representation, each sector $S\mid\bar S$ assigns $U(1)$ vertex charges $Q_i=+1/4$ ($i\in S$) and $Q_i=-1/4$ ($i\in\bar S$), whose contraction yields $\omega_S=\prod_{i<j}d_{ij}^{Q_i Q_j}$; inserting the two-replica BCC operator $\mathcal B_2=\chi_1\chi_2\propto\partial\phi$ at $0$ and $\infty$ then multiplies each sector by $1-(\sum_i Q_i z_i)(\sum_i Q_i/z_i)=1-|D_S|^2/16$ via Wick contraction with the vertex operators. Combining these ratios gives the exact finite-$\epsilon$ second-R\'enyi mutual-information excess
\begin{equation}
 \Delta I_2\equiv\Delta S_{L,2}+\Delta S_{R,2}-\Delta S_{L\cup R,2}=\log\frac{R_2(L\cup R)}{R_2(L)R_2(R)}.
\end{equation}

At a coincident mirror entry front ($a_L=a_R=a$, $t=a+\epsilon s$) in the incoming far tail $s\to-\infty$ ($p=y^2\sim(4s^2)^{-1}\to 0$), the four surviving twists $\{+1,e^{2\ii\vartheta},-1,-e^{2\ii\vartheta}\}$ pair into two short branch cuts of angular length $2\vartheta\simeq 2\sqrt p$, connecting $+1$ to $e^{2\ii\vartheta}$ and $-1$ to $-e^{2\ii\vartheta}$. Expanding the $n=2$ two-cut limit $\Delta I_{2,\rm mirror}^{\rm in}=\log\big[(1+(1-p)^{9/8})/\big((1+(1-p)^{1/8})(1-p/4)^2\big)\big]$ yields $I_{2,++}^{\rm in}=\frac{1}{512}p^2+O(p^3)$ and $\Delta I_{2,\rm mirror}^{\rm in}=-\frac{1}{32}p^2+O(p^3)$.

Because the higher-genus spin-structure sum has no known analytic continuation to $n\to 1$, we obtain the von Neumann tail from the general-$n$ short-cut replica OPE~\cite{Calabrese:2010he,Coser:2013qda} in the fixed-boundary vacuum channel, where the lightest boundary quasiprimary above the identity is the chiral stress tensor $T$. At $n=2$, the single-replica $T_j$ channel reproduces the $O(p^2)$ tail above (scaling linearly with $\gamma_h=-15$), whereas its contribution to the normalized ratio is $O((n-1)^2)$ and vanishes upon differentiating at $n=1$. The leading $n\to 1$ contribution to $\Tr(\rho_{L\cup R}^n)/[\Tr(\rho_L^n)\Tr(\rho_R^n)]=1+c_T(n)\gamma_h^2 p^4+\cdots$ therefore comes from the two-replica bilocal $T_j T_k$ ($j\neq k$), where
\begin{equation}
 c_T(n)=\frac{n}{2(2n)^8}\sum_{k=1}^{n-1}\csc^8\!\left(\frac{\pi k}{n}\right),
 \qquad
 c_T'(1)=\frac{1}{1260},
\end{equation}
and $\gamma_h\equiv\langle T(1)T(-1)\rangle_h^{\rm conn}/\langle T(1)T(-1)\rangle_0=1-16h/c$ follows from the connected two-point function $\langle T(z)T(w)\rangle_h^{\rm conn}=\frac{c}{2(z-w)^4}+\frac{2h}{zw(z-w)^2}$. Differentiating at $n=1$ gives $I_1^{\rm in}=c_T'(1)\gamma_h^2 p^4+o(p^4)$; for the Ising $(+,+)$ vacuum ($\gamma_0=1$) and $(+,-)$ state ($c=h_\chi=1/2$, $\gamma_h=-15$, $\gamma_h^2=225$), this yields $I_{1,++}^{\rm in}=\frac{1}{1260}p^4+o(p^4)$, $I_{1,+-}^{\rm in}=\frac{225}{1260}p^4+o(p^4)$, and
\begin{equation}
 \Delta I_{1,\rm mirror}^{\rm in}=\frac{8}{45}p^4+o(p^4)\sim\frac{1}{1440|s|^8}
 \qquad (s\to-\infty),
\end{equation}
which differs in both sign and power from $\Delta I_{2,\rm mirror}^{\rm in}\sim -p^2/32$.

\section{Holographic BCC geometry and HRT saddles}
\label{app:holo-bcc-geometry}

\paragraph{Global geometry and HRT geodesics.}

In the flat strip frame $s=(L/\pi)\log z=\tau+\ii x$ ($0<x<L$), the intersecting-brane saddle of Sec.~\ref{sec:bcc-cusp}~\cite{Geng:2021iyq,Miyaji:2022dna,Biswas:2022xfw} has the global $\mathrm{AdS}_3$ metric
\be
\dd \ell_M^2=\ell^2\left[
\dd\rho^2+\cosh^2\rho\,\frac{\dd\tau^2}{z_0^2}
+\sinh^2\rho\,\dd\phi^2\right],
\label{eq:bcc-global-metric}
\ee
with $x=z_0\phi$ ($0<\phi<2\vartheta_0$) and $L=2z_0\vartheta_0$ ($2\vartheta_0=\pi\alpha$). Passing to Lorentzian unit $\mathrm{AdS}_3$ embedding space $\mathbb R^{2,2}$ with signature $(-,-,+,+)$, the real-time interval endpoints $(x_j,t)$ map to boundary null vectors
\begin{equation}
 P_j=(\cos T_j,\sin T_j,\cos\phi_j,\sin\phi_j),\qquad
 T_j=\frac{\alpha}{2}(\varphi_j^--\varphi_j^+),\qquad
 \phi_j=\alpha\Theta_j,\qquad \delta_j=\alpha\delta \mathcal J_j,
\label{eq:holo-bcc-hrt-endpoints}
\end{equation}
with rescaled UV cutoff $\delta_j$ and kinematics $(\varphi_j^\pm,\Theta_j,\mathcal J_j)$ defined in \eqref{eq:holo-bcc-entropy-kinematics}. For a bulk point $Y\in\mathbb R^{2,2}$ obeying $Y\cdot Y=-1$, the physical bulk region is $n_r\cdot Y\le \sinh\eta_r$ ($r\in\{a,b\}$) with $n_a=(0,0,0,-1)$ and $n_b=(0,0,-\sin(2\vartheta_0),\cos(2\vartheta_0))$. The renormalized lengths of a connected geodesic between endpoints $i$ and $j$, and of a geodesic from endpoint $j$ ending orthogonally on $Q_r$ at $Y_{jr}$, are $\ell_{ij}/\ell=\log[K_{ij}/(\delta_i \delta_j)]$ and $\ell_{jr}/\ell=\log(W_{jr}/\delta_j)$, where
\begin{align}
 K_{ij}&=-2P_i\cdot P_j=4\sin\frac{\alpha|\varphi_i^--\varphi_j^-|}{2}\sin\frac{\alpha|\varphi_i^+-\varphi_j^+|}{2},\label{eq:holo-bcc-hrt-connected}\\
 Y_{jr}&=\sinh\eta_r\,n_r+\cosh\eta_r\,\frac{P_j-k_{jr}n_r}{|k_{jr}|},\qquad k_{jr}=P_j\cdot n_r<0,\label{eq:holo-bcc-hrt-foot}\\
 W_{ja}&=2\sin\phi_j\,e^{\eta_a},\qquad W_{jb}=2\sin(2\vartheta_0-\phi_j)\,e^{\eta_b}.\label{eq:holo-bcc-hrt-weights}
\end{align}
At equal tension, each of the two competing HRT saddles lies within the physical bulk whenever it dominates. Parameterizing the nearer $Q_a$ leg by the proper-length parameter $u=\operatorname{arcsinh}(n_a\cdot Y)\le\eta$ yields $(n_b-n_a)\cdot Y=-[1+\cos(2\vartheta_0)]\sinh u-\sin(2\vartheta_0)\cot\phi_j\cosh u\le 0$ for $\phi_j<\vartheta_0$, so the leg never crosses $Q_b$; sweeping these constant-time legs across the boundary interval (where $|\dd T/\dd\phi|<1$) then gives an explicit achronal homology surface~\cite{Hubeny:2007xt}. The connected geodesic $Y(s)=(e^sP_1+e^{-s}P_2)/\sqrt{K_{12}}$ stays inside the physical bulk automatically for $\mathcal T\ge 0$, while for $\mathcal T<0$ it requires $4\sin\phi_1\sin\phi_2/K_{12}\ge \sinh^2\eta$, a condition already implied whenever $C$ dominates over $aa$.

For two opposite-side windows $L=[-b_L,-a_L]$ and $R=[a_R,b_R]$ inside their overlap $\max(a_L,a_R)<t<\min(b_L,b_R)$, the union $L\cup R$ is governed by the cross-join saddle $(0b)(12)(3a)$ with weight $W_{0b}K_{12}W_{3a}$. For each individual window, the HRT entropy minimizes between the connected geodesic and the disconnected brane-ending legs, with the inner endpoints $1$ and $2$ near $\phi=\vartheta_0$ terminating on whichever brane has smaller tension $\eta_{\min}=\min(\eta_a,\eta_b)$; thus $W_L=\min(K_{01},W_{0b}W_{1r_{\min}})$ and $W_R=\min(K_{23},W_{2r_{\min}}W_{3a})$. Evaluating the narrow-slit asymptotics of $I_\alpha^{\rm hol}=\frac{c}{6}\log[W_L W_R/(W_{0b}K_{12}W_{3a})]$ yields
\begin{equation}\begin{aligned}
 \frac{I_\alpha^{\rm hol}}{c}
 &=\frac16\log\!\Bigg[
 \frac{4\sin^2(\pi\alpha/2)}{(\alpha\epsilon)^2}
 \frac{(t^2-a_L^2)(t^2-a_R^2)}{(a_L+a_R)^2 e^{\eta_a+\eta_b}}\\[-2pt]
 &\qquad{}\times  \min\!\big(r_L(t),e^{\eta_b+\eta_{\min}}\big)
 \min\!\big(r_R(t),e^{\eta_a+\eta_{\min}}\big)\Bigg]+o(1),
 \label{eq:wedge-holo-bcc-mi}
\end{aligned}\end{equation}
where $r_j(t)=\frac{(b_j-a_j)(b_j-t)}{2b_j(t+a_j)}$ ($j=L,R$). Subtracting the homogeneous reference ($\alpha=1$) at equal tension cancels all window- and tension-dependent factors, leaving the overlap plateau excess $\Delta I^{\rm hol}=\frac{c}{3}\log[\sin(\pi\alpha/2)/\alpha]+o(c)=2\mathcal B_\alpha(\pi/2)+o(c)$ quoted in Sec.~\ref{sec:wedge-mutual-information}.

\paragraph{Split-receiver geometry.}
For the equal-tension split-receiver tripartite information $I_3(L:R_1:R_2)=I(L:R_1)+I(L:R_2)-I(L:R_1\cup R_2)$ introduced in Sec.~\ref{sec:wedge-mutual-information}, we take a left interval $L=[-b_L,-a_L]$ and split a right receiver $[a,b]$ around an interior point $x_{\rm mid}\in(a,b)$ by a gap of width $\Delta$ into two disjoint intervals $R_1=[a,x_{\rm mid}-\Delta/2]$ and $R_2=[x_{\rm mid}+\Delta/2,b]$ (with $0<a_L<x_{\rm mid}<b_L$), giving the six ordered endpoints $(x_0,x_1,x_2,x_3,x_4,x_5)=(-b_L,-a_L,a,x_{\rm mid}-\Delta/2,x_{\rm mid}+\Delta/2,b)$. Letting $W_X$ denote the minimal product of $K_{ij}$ and $W_{ia},W_{ib}$ among admissible achronal saddles of subregion $X$, the holographic tripartite information~\cite{Hayden:2011ag,Wall:2012uf} takes the form
\begin{equation}
 \frac{I_3^{\rm hol}}{c}=\frac16\log
 \frac{W_L W_{R_1} W_{R_2}W_{LR_{12}}}{W_{LR_1}W_{LR_2}W_{R_{12}}}.
 \label{eq:holo-tripartite-products}
\end{equation}
At $t=x_{\rm mid}$, the left-moving front lies inside $L$ while the right-moving front sits in the gap between $R_1$ and $R_2$. In the limit $\epsilon\ll\Delta\ll 1$, endpoints $1,2,3$ sit near the midpoint $\vartheta_0$, $0$ lies within $O(\epsilon)$ of $Q_b$, and $4,5$ lie near $Q_a$. Consequently, $R_1$ is governed by its connected geodesic $W_{R_1}=K_{23}$, whereas $R_2$ minimizes between its connected geodesic and $Q_a$-ending legs, $W_{R_2}=\min(K_{45},W_{4a}W_{5a})$, giving the disconnected right-union weight $W_{\rm disc}=W_{R_1}W_{R_2}$. The competing nested right-union saddle pairs the gap geodesic $K_{34}$ with the outer cap between $2$ and $5$, which likewise minimizes between the connected cap and $Q_a$-ending legs, $W_{\rm nest}=K_{34}\min(K_{25},W_{2a}W_{5a})$. Reusing $r_j(t)=\frac{(b_j-a_j)(b_j-t)}{2b_j(t+a_j)}$ from \eqref{eq:wedge-holo-bcc-mi} and denoting its $a\to t$ counterpart for $R_2$ by $r_{R_2}(t)=\frac{(b-t)^2}{4bt}$, the narrow-slit ratio of the two saddles is
\begin{equation}
 \frac{W_{\rm disc}}{W_{\rm nest}}
 \sim \frac{\alpha^2}{\sin^2(\pi\alpha/2)}\frac{2t(t-a)}{t+a}
 \frac{\min(r_{R_2}(t),e^{2\eta})}{\min(r_R(t),e^{2\eta})}
 \frac{\epsilon^2}{\Delta^3},
 \label{eq:gap-competing-weights}
\end{equation}
where the scaling $W_{\rm disc}\propto \epsilon^4/\Delta^2$ versus $W_{\rm nest}\propto \epsilon^2\Delta$ yields the cross-gap reconstruction threshold
\begin{equation}
 \Delta_{\rm crit}=C(\alpha)\epsilon^{2/3}+o(\epsilon^{2/3}),
 \qquad C(\alpha)=
  \left[\frac{\alpha^2}{\sin^2(\pi\alpha/2)}\frac{2t(t-a)}{t+a}
  \frac{\min(r_{R_2}(t),e^{2\eta})}{\min(r_R(t),e^{2\eta})}\right]^{1/3}.
 \label{eq:gap-critical-prefactor}
\end{equation}

\begin{figure}[tbp]
  \centering
  \includegraphics[width=\linewidth]{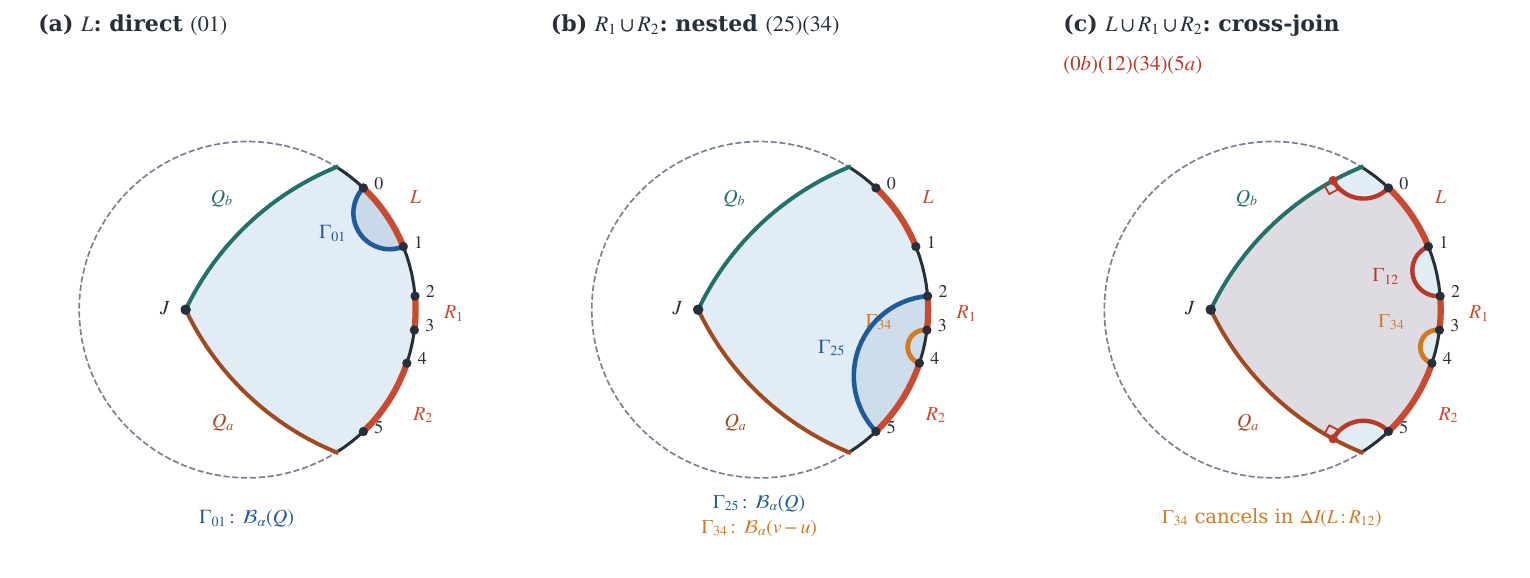}
  \caption{Dominant HRT saddles in the intermediate-gap regime $\epsilon\ll\Delta\ll\Delta_{\rm crit}(\alpha)$. (a) Single-interval geodesic $\Gamma_{01}$ for $L$. (b) Nested right-union saddle $(25)(34)$ for $R_1\cup R_2$. (c) Six-endpoint cross-join $(0b)(12)(34)(5a)$ for $L\cup R_1\cup R_2$, where the common gap geodesic $\Gamma_{34}$ cancels against (b) to yield $\Delta I_3^{\rm hol}\to -2\mathcal B_\alpha(\pi/2)$.}
  \label{fig:wedge-bcc-i3-hrt-saddles}
\end{figure}

In the intermediate regime $\epsilon\ll\Delta\ll\Delta_{\rm crit}(\alpha)$ (Fig.~\ref{fig:wedge-bcc-i3-hrt-saddles}), the left window minimizes between its connected geodesic and $Q_b$-ending legs, $W_L=\min(K_{01},W_{0b}W_{1b})$, while the dominant multi-interval saddles are $W_{R_{12}}=W_{\rm nest}$, $W_{LR_1}=W_{0b}K_{12}W_{3a}$, $W_{LR_2}=W_{0b}K_{14}W_{5a}$, and $W_{LR_{12}}=W_{0b}K_{12}K_{34}W_{5a}$. Canceling common factors and the gap geodesic $K_{34}$ in \eqref{eq:holo-tripartite-products} leaves $W_L W_{\rm disc}/[W_{0b}W_{3a}K_{14}\min(K_{25},W_{2a}W_{5a})]$, whose narrow-slit asymptotics give
\begin{equation}
 \frac{I_{3,\alpha}^{\rm hol}}{c}
 =\frac16\log\!\left[
 \frac{\alpha^2}{\sin^2(\pi\alpha/2)}
 \frac{(t-a)(t-a_L)}{(t+a)(t+a_L)}
 \frac{\min(r_L(t),e^{2\eta})\,\min(r_{R_2}(t),e^{2\eta})}{e^{2\eta}\min(r_R(t),e^{2\eta})}
 \left(\frac{\epsilon}{\Delta}\right)^2
 \right]+o(1).
 \label{eq:gap-homogeneous-i3}
\end{equation}
The interval and tension factors cancel upon subtraction of the homogeneous result ($\alpha=1$). The plateau in Sec.~\ref{sec:wedge-mutual-information} is therefore
\[
 \Delta I_3^{\rm hol}\to -\frac{c}{3}\log\!\left[\frac{\sin(\pi\alpha/2)}{\alpha}\right]=-2\mathcal B_\alpha(\pi/2).
\]

\section{Entanglement-wedge cross-sections}
\label{app:ewcs}

\paragraph{Exclusion of junction-ending cross-sections.}

In the equal-tension single BCC join of Sec.~\ref{sec:wedge-mutual-information}, the entanglement wedge of the cross-join overlap saddle $(0b)(12)(3a)$ contains the brane junction $J=Q_a\cap Q_b$ (Fig.~\ref{fig:holo-bcc-mi-rt}(c)). To determine the reflected entropy $S_R(L:R)=2E_W$, we check whether a minimal entanglement-wedge cross-section starting on $\Gamma_{12}$ can terminate directly on $J$ rather than on one of the two brane arcs $Q_a$ or $Q_b$.

Consider a candidate geodesic of length $\lambda>0$ connecting a point $X\in\Gamma_{12}$ to a junction point $Y\in J$ at equal tension, where the physical bulk satisfies $n_r\cdot Y\le\sinh\eta$ for $r\in\{a,b\}$. Because $J$ is a static worldline in global $\mathrm{AdS}_3$~\cite{Miyaji:2022dna}, extremizing the length over the junction time aligns $Y$ with the constant-time slice of $X$, reducing the geometry to a constant-time hyperbolic plane $\mathbb H^2$. In this slice, the geodesic parameterized by proper length $\sigma\in[0,\lambda]$ is
\begin{equation}
 Y(\sigma)=\frac{\sinh(\lambda-\sigma)\,Y+\sinh\sigma\,X}{\sinh\lambda},
\end{equation}
with inward unit tangent $V=Y'(0)=(X-\cosh\lambda\,Y)/\sinh\lambda$ at $Y$. Since the geodesic enters the physical bulk wedge, $n_a\cdot V\le 0$ and $n_b\cdot V\le 0$, so $V$ is a nonnegative linear combination of the two inward unit tangent vectors $e_a,e_b$ along $Q_a,Q_b$ at the convex junction. Positive-definiteness of the spatial metric then implies $V\cdot e_r>0$ for at least one brane $r\in\{a,b\}$, so displacing the foot by $\delta s>0$ along $Q_r$ strictly shortens the geodesic at first order: $\delta\lambda=-\delta s\,(V\cdot e_r)<0$. Thus, a junction-ending cross-section cannot be a local minimum whenever the improving brane arc is available and the candidate remains strictly spacelike-separated from the other HRT components, leaving aside null-separated boundary configurations.

\paragraph{Cross-section candidates and negative-tension limit.}
Consider the single brane of uniform tension in Sec.~\ref{sec:multi-sheet-holographic-mi}. For a connected wedge, $E_W=c\lambda/6$, where $\lambda$ is the minimum length of an admissible curve that divides the wedge in the physical bulk~\cite{Takayanagi:2017knl,Dutta:2019gen,Kusuki:2019evw,Kusuki:2022bic}. The extremal curves fall into two families.
\begin{enumerate}
\item \emph{Normal brane connector} from a bulk geodesic $\Gamma_{ij}$ to $Q$: extremizing over the foot on $\Gamma_{ij}$ and the orthogonal foot on $Q$ gives
\begin{equation}
 \lambda_Q(\Gamma_{ij})=\operatorname{arcsinh}\sqrt{\frac{W_iW_j}{G_{ij}}}+\eta,
 \label{eq:app-ewcs-brane}
\end{equation}
provided $\sqrt{W_iW_j/G_{ij}}>\sinh|\eta|$ when $\eta<0$ so that the foot lies inside the physical bulk.
\item \emph{Two-curve connector} between two spacelike geodesics $\Gamma_{ij}$ and $\Gamma_{kl}$, which may be two bulk geodesics or a bulk geodesic and an orthogonal brane leg: extremizing over both feet gives
\begin{equation}
 \cosh\lambda=\frac{\sqrt{G_{ik}G_{jl}}+\sqrt{G_{il}G_{jk}}}{\sqrt{G_{ij}G_{kl}}}
 \label{eq:app-ewcs-twocurve}
\end{equation}
for two bulk geodesics, with the analogous brane-leg contraction obtained by replacing the second endpoint of the leg with $n_Q$.
\end{enumerate}

For the $\nu=4$ mirror $AD$ mixed wedge in the connected window $0<\eta<\log r(t)$, one has $W_2=W_3\to 1/\sqrt2$ and $G_{23}\to 1/2$, so \eqref{eq:app-ewcs-brane} gives $\lambda_Q=\operatorname{arcsinh}(1)+\eta=\log(1+\sqrt 2)+\eta+o(1)$, reproducing \eqref{eq:g4-holo-ewcs-ad}.

For the $\nu=4$ mirror $BC$ channel inside the overlap $a<t<b$, the nested wedge ${\cal W}_{\rm nest}$ dominates whenever $\eta\ge 0$ and $r(t)>1$; even at $\eta=0$, finite-$\epsilon$ corrections keep $\phi_1>\pi/4$ and hence $G_{14}/(W_1W_4)=\cot^2\phi_1<1$, selecting ${\cal W}_{\rm nest}$. Its minimal cross-section bridges $\Gamma_{23}$ and $\Gamma_{14}$, so \eqref{eq:app-ewcs-twocurve} gives $\lambda_{\rm nest}=2\operatorname{arcsinh}\sqrt{r(t)}+O(\epsilon)$, hence $S_R/c=\frac23\log(\sqrt{r}+\sqrt{1+r})+O(\epsilon)$ and
\begin{equation}
 \frac{h_M(B:C)}{c}=\frac23\log\!\left(1+\sqrt{1+r(t)^{-1}}\right)+O(\epsilon)>\frac23\log 2,
\end{equation}
consistent with the corresponding two-endpoint Markov-gap value in Ref.~\cite{Hayden:2021gno}. At fixed negative tension $\eta<0$ with $r(t)>e^{\eta}$, however, ${\cal W}_{\rm mix}$ dominates and the wedge is bounded by $\Gamma_{23}$ together with the two outer brane legs $\Gamma_{1Q}$ and $\Gamma_{4Q}$. The direct brane connector \eqref{eq:app-ewcs-brane} diverges as $\log(1/\epsilon)$ because $G_{23}\sim\epsilon^2$, whereas the two-curve cross-section from $\Gamma_{23}$ to either outer leg $\Gamma_{1Q}$ or $\Gamma_{4Q}$ has a shorter $\frac12\log(1/\epsilon)$ divergence,
\begin{equation}
 \lambda_{\rm leg}=\log\!\left[\frac{4}{\sqrt{\epsilon}}\sqrt{\frac{b^2-t^2}{b}}\Big(\sqrt{(b+t)r(t)}+\sqrt{1+(b+t)r(t)}\Big)\right]+O(\epsilon),
\end{equation}
and stays strictly inside the physical bulk with $n_Q\cdot Y<\sinh\eta$. Combining $S_R/c=\lambda_{\rm leg}/3$ with $I_{BC}^{\rm hol}/c=(\log r(t)+|\eta|)/3+o(1)$ yields
\begin{equation}
 \frac{h_M(B:C)}{c}=\frac13\big(\lambda_{\rm leg}-\log r(t)+\eta\big)+O(\epsilon)=\frac16\log\frac{1}{\epsilon}+O(1).
\end{equation}
Thus, at fixed $\eta<0$ and $\epsilon\to 0$, $h_M(B:C)/c$ diverges logarithmically while $I_{BC}^{\rm hol}/c$ stays bounded. Setting $\eta=0$ first instead selects the nested branch with finite $h_M(B:C)/c$.

\bibliographystyle{unsrtnat}
\raggedright
\bibliography{references}
\end{document}